\documentclass[a4paper,11pt]{article}
\usepackage{jheppub} 
\usepackage{physics}
\usepackage{slashed}
\usepackage{caption}
\usepackage{xcolor}
\usepackage{comment}
\usepackage{multirow}
\usepackage{graphics}
\usepackage{float}
\usepackage{cancel}
\usepackage{soul}
\usepackage{cases}
\usepackage{array}
\usepackage{mathtools}  
\usepackage{amsfonts}
\usepackage{hyperref}
\usepackage{amsmath}
\usepackage{amssymb}
\usepackage{tcolorbox}
\usepackage{tikz} 
\usepackage{tikz-cd}
\usepackage{tcolorbox}
\usepackage{booktabs}
\usepackage{mdframed}
\usepackage{tikz}
\usepackage{amsmath}
\usepackage{amssymb}
\usepackage{mathrsfs}
\usepackage{amsthm}
\newtheorem{proposition}{Proposition}[section]
\usepackage[utf8]{inputenc}
\usepackage{textgreek}
\usetikzlibrary{arrows.meta,decorations.pathreplacing,calc}

\definecolor{boson}{HTML}{2166AC}
\definecolor{fermion}{HTML}{C75B12}
\definecolor{bosonfill}{HTML}{E7F0FA}
\definecolor{commonfill}{HTML}{F0EDF7}
\definecolor{gridcolor}{HTML}{C9CFD6}
\definecolor{ink}{HTML}{26323F}
\usepackage{graphicx,amsmath,amssymb,tikz}
\usetikzlibrary{arrows.meta,decorations.markings}

\tikzset{
  frame/.style={draw=ink,line width=0.45pt},
  gridline/.style={draw=gridcolor,line width=0.25pt},
  wboundary/.style={draw=boson,line width=0.85pt},
  Gboundary/.style={draw=fermion,line width=0.85pt,dash pattern=on 3pt off 2pt},
  ticktext/.style={font=\scriptsize,text=ink},
}
\newcommand{\wmark}[3]{\fill[boson] (#1,#2) circle[radius=#3];}
\newcommand{\Gmark}[3]{%
  \draw[fermion,fill=white,line width=0.55pt]
    ($(#1,#2)+(0,#3)$) --
    ($(#1,#2)+(#3,0)$) --
    ($(#1,#2)+(0,-#3)$) --
    ($(#1,#2)+(-#3,0)$) -- cycle;
}
\newcommand{\bothmark}[3]{%
  \Gmark{#1}{#2}{#3}
  \fill[boson] (#1,#2) circle[radius=0.95pt];
}
\newcommand{\plotframe}[1]{%
  \draw[frame] (-2,-2) rectangle (6,6);
  \foreach \v in {-2,...,6}{
    \draw[ink,line width=0.4pt] (\v,-2) -- ++(0,-0.10);
    \node[ticktext,anchor=north] at (\v,-2.13) {$\v$};
    \draw[ink,line width=0.4pt] (-2,\v) -- ++(-0.10,0);
    \node[ticktext,anchor=east] at (-2.14,\v) {$\v$};
  }
  \node[text=ink] at (2,-2.75) {$p$};
  \node[text=ink] at (-2.85,2) {$#1$};
}
\definecolor{Vcolour}{HTML}{00856A}

\newcommand{\Vmark}[3]{%
  \begin{scope}[shift={(#1,#2)}]
    \draw[draw=Vcolour,fill=white,line width=0.55pt]
      (0,#3) -- (-#3,-#3) -- (#3,-#3) -- cycle;
  \end{scope}%
}
\tikzset{
  Vboundary/.style={
    draw=Vcolour,line width=0.9pt,dash pattern=on 4pt off 2pt
  }
}

\title{\boldmath\boldmath From Light-Ray Supersymmetry to $\mathcal{L}_{\Lambda}w_{1+\infty}$ Algebras}

\author{Dhruva K.S.}

\affiliation{Department of Theoretical Physics, Tata Institute of Fundamental Research,\\
Homi Bhabha Rd, Mumbai 400005, India}

\emailAdd{dhruva.s@tifr.res.in}

\abstract{We show that three-dimensional $\mathcal{N}=1,2$ interacting superconformal field theories in which the lowest twist operators are the identity and the stress tensor multiplet, contain a supersymmetric $\mathcal{L}_{\Lambda}w_{1+\infty}$ algebra. It includes the global superconformal algebra as a subalgebra and is generated by the supersymmetric light ray operator defined in \href{https://arxiv.org/pdf/2609.39691}{[2609.39691]} whose anticommutator is the averaged null energy operator, together with its superconformal descendants and their graded commutators. This analysis provides the supersymmetric completion of the construction by Strominger and Wei presented in \href{https://arxiv.org/pdf/2603.26459}{[2603.26459]}. We then show at first order in perturbation theory in a cosmological constant expansion of the AdS String theory Virasoro-Shapiro amplitude, that this algebra is realized by the conformally soft modes of the positive helicity graviton multiplet. Finally, as an application of this construction, we derive an infinite set of positivity conditions, one of which coincides with the averaged null energy condition. }

\begin{document}
\maketitle

\section{Introduction}
The celebrated Anti de-Sitter/Conformal Field theory correspondence \cite{Maldacena:1997re,Witten:1998qj,Gubser:1998bc} has been our greatest window to peer into the realm of quantum gravity. It was discovered by Maldacena who proposed a duality between Type IIB String theory on AdS$_5\times S^5$ and $SU(N)$ $\mathcal{N}=4$ super Yang-Mills theory. It is a concrete and explicit realization of the holographic principle of `t Hooft and Susskind \cite{tHooft:1993dmi,Susskind:1994vu}. On general grounds, we expect any theory of quantum gravity, not just those that are asymptotically AdS, to be described by a lower dimensional boundary theory. It is thus important to understand the mechanism of holography in other contexts, such as in asymptotically de-Sitter \cite{Strominger:2001pn} and flat spacetimes \cite{Susskind:1998vk}. Unlike AdS/CFT where we have a top-down approach using String theory, we mostly need to rely on bottom-up symmetry based approaches in these other spacetimes. Therefore, it is of great interest to import ideas from AdS/CFT that can perhaps be generalized. Sometimes however, this can go in the reverse direction. In asymptotically flat spacetime, infinite dimensional $\mathfrak{bms}$ algebras act on graviton S-matrices with the associated Ward identities producing the leading and sub-leading soft graviton theorems \cite{Strominger:2013jfa,He:2014laa,Kapec:2014opa}. The infinite tower of (positive helicity) conformally soft gravitons remarkably organize into a $w_{1+\infty}$ algebra \cite{Guevara:2021abz,Strominger:2021mtt}. Similarly, the tower of (positive helicity) conformally soft gluons is organized by the S-algebra \cite{Guevara:2021abz}. 

A natural question to ask is if these asymptotic symmetries continue to exist and describe interesting physics when we turn on a non-zero cosmological constant. The answer to this question is affirmative. In non-Abelian gauge theory, the same $S-$algebra as in asymptotically flat spacetime was found in asymptotically AdS$_4$ spacetime, for the leading soft-gluons at tree level \cite{Sheta:2025oep}, which can be attributed to conformal invariance. The interesting feature of the construction is that the soft gluons map to the light-transforms of the dual conformal theory conserved current, whose conformal descendants generate the S-algebra. As for gravity, a  $\Lambda-$deformed $w_{1+\infty}$ algebra that acts on tree-level AdS$_4$ Einstein gravity was found, by considering a perturbative cosmological constant expansion up to first order around flat spacetime \cite{Taylor:2023ajd}. More recently, it has also been realized intrinsically from a conformal field theory analysis using the averaged null energy operator and it's conformal descendants, that generalizes the previous results to strong coupling \cite{Strominger:2026yrh}. The gravitational flux permitting boundary conditions that lead to this algebra have also been found and it has been derived classically \cite{DiGiacomo:2026oku}. It has also been realized from a twistor theoretic analysis \cite{Bittleston:2024rqe, Goodenbour:2026wkp}. See \cite{Mago:2021wje,Himwich:2025ekg,Banerjee:2026olu,Himwich:2026exq,Zhu:2026ova,Heuveline:2026nxq,Krishna:2026xxo} for more progress in answering this question. 

An important direction to pursue is to incorporate supersymmetry and supergravity into these frameworks. This is because our best understood examples of holography involve (often maximal) supersymmetric theories. In asymptotically flat spacetime, supersymmetric extensions of the celestial soft algebras have been derived, see for instance \cite{Jiang:2021ovh}. In \cite{Tropper:2024evi}, the cosmological constant deformation of the supersymmetric $w_{1+\infty}$ algebra was determined using twistor theoretic methods. This raises two questions that form the subject of this paper. 
\begin{itemize}
    \item How does the $\mathcal{N}=1$ supersymmetric $\mathcal{L}_{\Lambda}w_{1+\infty}$ algebra arise from the intrinsic CFT$_3$ point of view?
    \item How do curvature corrections to four dimensional flat space supergravity amplitudes encode this algebra?
\end{itemize}
We answer both these questions in this paper. In \cite{Cordova:2018ygx}, Cordova and Shao showed that every CFT$_d$ has a generalized $\mathfrak{bms}_d$ algebra realized by light-ray operators constructed out of the stress tensor. In \cite{Strominger:2026yrh}, the orbit of these operators under the conformal group (specialized to $d=3$) and commutators thereof were constructed, resulting in the $\Lambda=-1$ $\mathcal{L}_{\Lambda}w_{1+\infty}$ algebra providing an intrinsic CFT realization. In \cite{S:2026dsj}, generalized $\mathcal{N}-$extended supersymmetric $\mathfrak{bms}_3$ and $\mathfrak{bms}_4$ super-algebras were constructed in generic three and four dimensional superconformal field theories. These algebras are realized through light-ray operators constructed out of the supersymmetry current, stress tensor and the $R-$symmetry current. These operators do not close under the action of the super-conformal group and thus it is of interest to study their orbit much like the non-supersymmetric analysis of \cite{Strominger:2026yrh}. In this paper, we show that for $\mathcal{N}=1,2$, $d=3$ SCFTs which satisfy the closure assumption of appendix \ref{app:Closure}\footnote{In short, we consider theories where the members of the stress tensor multiplet are the only twist one operators.}, this results in the supersymmetric $\mathcal{L}_{\Lambda}w_{1+\infty}$ superalgebra which we denote $\mathcal{L}_{\Lambda}\mathfrak{s}w_{1+\infty}$.

We also perform a perturbative bulk analysis in the form of a cosmological constant expansion away from flat spacetime for $\mathcal{N}=1$ supergravity, determining the first order corrections to the graviton and gravitino four point amplitudes from the AdS Virasoro-Shapiro String theory amplitude \cite{Alday:2023jdk, Taylor:2023ajd}. We show that the positive helicity conformally soft particles give rise to the $\mathcal{L}_{\Lambda}\mathfrak{s}w_{1+\infty}$ algebra, providing a bulk realization of our CFT results. 

\subsection*{Outline}
In section \ref{sec:LLambdawinfNeq1}, we setup the CFT$_3$ construction of the supersymmetric $\mathcal{L}_{\Lambda}w_{1+\infty}$ algebra and derive it's superconformal and supersymmetric $\mathfrak{bms}_3$ subalgebras. We then discuss the construction of the lowest weight states and then show that the remaining generators can be obtained by acting on them with the superconformal generators. We then generalize this construction to theories with $\mathcal{N}=2$ supersymmetry in section \ref{sec:Neq2}, constructing the relevant subalgebras, the lowest weight states, and deriving the $\mathcal{N}=2$ supersymmetric $\mathcal{L}_{\Lambda}w_{1+\infty}$ algebra. We switch gears in section \ref{sec:bulkanalysis} where we take a perturbative bulk point of view. We treat the AdS four point boundary correlators of gravitons and gravitinos perturbatively in a cosmological constant expansion about the Minkowski spacetime scattering amplitude. We work to first order in perturbation theory and derive the corrections to the celestial operator product expansions and show that the corresponding mode algebra is the supersymmetric $\mathcal{L}_{\Lambda}w_{1+\infty}$ algebra. Finally, we discuss in section \ref{app:Positivity}, an implication of the supersymmetric $\mathcal{L}_{\Lambda}w_{1+\infty}$ algebra in deriving an infinite set of positivity conditions. 

We also have a few appendices to support the material in the main-text. In appendix \ref{app:Minkowski}, we discuss our conventions and notations for three dimensional Minkowski spacetime. In appendix \ref{app:EinsteinCylinder}, we discuss the conformal map from Minkowski spacetime to the Einstein cylinder, including the transformation of spinors and the light-ray operators of interest to us. In appendix \ref{app:Closure}, we discuss the important closure assumption in the CFT that is a necessary condition to derive the $\mathcal{L}_{\Lambda}w_{1+\infty}$ algebra. In appendix \ref{app:Jacobi}, we show how the Jacobi identity can be used to derive the mixed graviton-gravitino algebra starting from the bosonic and fermionic algebras. 

\section{The Supersymmetric $\mathcal{L}_{\Lambda}w_{1+\infty}$ Algebra}\label{sec:LLambdawinfNeq1}
In \cite{S:2026dsj}, we considered the following light-ray operators constructed out of the supersymmetry current and stress tensor defined on a null hypersurface for $\mathcal{N}=1$ superconformal field theories\footnote{We follow different conventions to \cite{S:2026dsj} here to be consistent with the conventions of \cite{Strominger:2026yrh}. Please see appendices \ref{app:Minkowski} and \ref{app:EinsteinCylinder} for details.},
\begin{align}
    &q(y)=\int_{-\infty}^{\infty}dy^+ \mathcal{J}_{+\uparrow}(y^-=0,y^+,y),\notag\\
    &\mathcal{E}(y)=\int_{-\infty}^{\infty}dy^+ T_{++}(y^-=0,y^+,y),\notag\\
    &\mathcal{K}(y)=\int_{-\infty}^{\infty}dy^+~y^+T_{++}(y^-=0,y^+,y),\notag\\
    &\mathcal{N}(y)=\int_{-\infty}^{\infty}dy^+ T_{+y}(y^-=0,y^+,y).
\end{align}
$\mathcal{E},\mathcal{K}$ and $\mathcal{N}$ are the Cordova-Shao operators \cite{Cordova:2018ygx} and $q$ is what we called the light-ray supersymmetry operator \cite{S:2026dsj}. Their algebra contains a $\mathcal{N}=1$ $\mathfrak{sbms}_3$ sub-algebra. The defining relation of light-ray supersymmetry is,
\begin{align}
    \{q(y_1),q(y_2)\}=2\delta(y_1-y_2)\mathcal{E}(y_2).
\end{align}
This formula follows from micro-causality, unitarity and the global supersymmetry algebra. It provides a realization of a square root of the averaged null energy operator $\mathcal{E}(y)$, thereby also ensuring it's positivity in any state, that is, the ANEC \cite{S:2026dsj}.

One can take these operators defined in Minkowski spacetime and transform them to the Einstein cylinder by a conformal transformation and Weyl rescaling. The transverse space then becomes a circle, rather than a real line, see appendix \ref{app:EinsteinCylinder} for the details.  $\mathcal{E},\mathcal{K}$ and $\mathcal{N}$ transform into \cite{Strominger:2026yrh},
\begin{align}\label{EKNCyl}
   &\mathcal{E}(\phi)=\frac{1}{2}\int_0^{\pi}d\tau^+ \sin^3(\tau^+)T_{++}(\tau^-=0,\tau^+,\phi),\notag\\
   &\mathcal{K}(\phi)=-\int_0^{\pi}d\tau^+ \sin^2(\tau^+)\cos(\tau^+)T_{++}(\tau^-=0,\tau^+,\phi),\notag\\
   &\mathcal{N}(\phi)=\int_0^{\pi}d\tau^+ \sin(\tau^+)T_{+\phi}(\tau^-=0,\tau^+,\phi).
\end{align}
We find that the light-ray supersymmetry operator becomes,
\begin{align}\label{qCyl}
    q(\phi)=\int_0^{\pi}d\tau^+\sin^2(\tau^+)\mathcal{J}_{+\uparrow}(\tau^-=0,\tau^+,\phi).
\end{align}
Defining the Fourier modes,
\begin{align}
    M_n=\mathcal{E}(e^{in\phi}),\mathcal{K}_n=\mathcal{K}(e^{in\phi}),\mathcal{N}_n=\mathcal{N}(e^{in\phi}), F_r=q(e^{ir\phi}), n\in\mathbb{Z}, r\in\mathbb{Z}+\frac{1}{2},
\end{align}
we find the following closed algebra,
\begin{align}
    &[M_n,M_m]=0, [\mathcal{K}_n,\mathcal{K}_m]=0,[\mathcal{N}_n,\mathcal{N}_m]=(n-m)\mathcal{N}_{n+m},\notag\\
    &[\mathcal{K}_n,M_m]=-iM_{n+m},[\mathcal{K}_n,\mathcal{N}_m]=n \mathcal{K}_{n+m},[\mathcal{N}_n,M_m]=-m M_{n+m},\notag\\
    &\{F_r,F_s\}=2M_{r+s},[F_r,M_n]=0,[\mathcal{K}_n,F_r]=-\frac{i}{2}F_{r+n},[\mathcal{N}_n,F_r]=-r F_{r+n}.
\end{align}
The operators \eqref{EKNCyl}, \eqref{qCyl} transform under the action of the $\mathcal{N}=1$ superconformal group OSp$(1|4)$. What we wish to show is that their orbit under the superconformal group results in a $\mathcal{L}_{\Lambda}w_{1+\infty}$ algebra in interacting $\mathcal{N}=1$ superconformal field theories, including those dual to $\mathcal{N}=1$ supergravity in AdS$_4$ spacetime with $\Lambda=-1$. 

The $\mathcal{L}_{\Lambda}w_{1+\infty}$ algebra is an infinite dimensional extension of the superconformal algebra $\mathfrak{osp}(1|4)$. It is important to note that this is not a symmetry algebra since the additional charges are not topological. However, they can give rise to interesting selection rules and relate different correlation functions. From the AdS$_4$ bulk perspective, one can view the supersymmetric $\mathcal{L}_{\Lambda}w_{1+\infty}$ algebra as a smooth cosmological constant deformation of the supersymmetric $\mathcal{L}w_{1+\infty}$ algebra that governs soft-theorems for gravitons and their superpartners in Minkowski spacetime. We denote the bosonic generators of this algebra as $w^{p}_{\Bar{m},m}$ and the fermionic generators as $G^p_{\Bar{m},m}$. The defining relations of the super-algebra are \cite{Tropper:2024evi},
\begin{align}\label{LLambdaw1infinity}
    &[w^p_{\Bar{m},m},w^q_{\Bar{n},n}]=\big(\Bar{m}(q-1)-\Bar{n}(p-1)\big)w^{p+q-2}_{\Bar{m}+\Bar{n},m+n}-\Lambda\big(m(q-2)-n(p-2)\big)w^{p+q-1}_{\Bar{m}+\Bar{n},m+n},\notag\\
    &[w^{p}_{\Bar{m},m},G^{q}_{\Bar{n},n}]=\big(\Bar{m}(q-1)-\Bar{n}(p-1)\big)G^{p+q-2}_{\Bar{m}+\Bar{n},m+n}-\Lambda\big(m(q-\frac{3}{2})-n(p-2)\big)G^{p+q-1}_{\Bar{m}+\Bar{n},m+n},\notag\\
    &\{G^p_{\Bar{m},m},G^{q}_{\Bar{n},n}\}=2\sqrt{\Lambda}w^{p+q-1}_{\Bar{m}+\Bar{n},m+n}.
\end{align}
One can check that all the graded Jacobi identities are satisfied, ensuring the consistency of the algebra. Setting $\Lambda=0$ results in the usual Minkowski spacetime $w_{1+\infty}$ algebra \cite{Strominger:2021mtt}. The case of interest to us is $\Lambda=-1$ (we also take $\sqrt{\Lambda}=i$) which corresponds to Lorentzian AdS$_4$ spacetime. In subsection \ref{subsec:Neq1ConfGen}, we first show that the conformal algebra $\mathfrak{osp}(1|4)$ is contained in \eqref{LLambdaw1infinity}. Then, we determine the $\mathcal{N}=1$ $\mathfrak{sbms}_3$ subalgebra in subsection \ref{subsec:Neq1sbms3}. Finally, we discuss in subsection \ref{subsec:LowestWeights} the lowest weight representations of \eqref{LLambdaw1infinity} and show that these correspond to the modes of the supersymmetric light-ray operator of \cite{S:2026dsj} and those of the averaged null energy operator, which are superpartners.
\subsection{The superconformal subalgebra}\label{subsec:Neq1ConfGen}
\begin{proposition}
    The global $\mathcal{N}=1$ superconformal symmetry algebra $\mathfrak{osp}(1|4)$ is a subalgebra of \eqref{LLambdaw1infinity} with $\Lambda=-1$.
\end{proposition}
\begin{proof}
     We define the modes,
\begin{align}\label{Neq1SCFTgeneraatorsHLLbar}
    &H_{\Bar{r},s;k}=\sqrt{2}i^{k}w^{\frac{3+k}{2}}_{\Bar{r}-\frac{k}{2},s+\frac{k}{2}},\notag\\
    &L_{n;k}=-i^kw^{1+\frac{k}{2}}_{-\frac{k}{2},n+\frac{k}{2}},\notag\\
    &\Bar{L}_{\Bar{n};k}=i^k w^{2+\frac{k}{2}}_{\Bar{n}-\frac{k}{2},\frac{k}{2}}.
\end{align}
These quantities are the Fourier modes of the light-transforms of the currents that generate the $\mathfrak{so}(3,2)$ conformal transformations \cite{Strominger:2026yrh}. For $k=0$ and $\Bar{r},s\in\{-\frac{1}{2},\frac{1}{2}\}, n,\Bar{n}\in\{-1,0,1\}$, these quantities generate the global $\mathfrak{so}(3,2)\cong \mathfrak{sp}(4)$ conformal algebra.
\begin{align}\label{sp4LLbarH}
    &[L_{m;0},L_{n;0}]=(m-n)L_{n+m;0},\notag\\
    &[\Bar{L}_{\Bar{m};0},\Bar{L}_{\Bar{n};0}]=(\Bar{m}-\Bar{n})\Bar{L}_{\Bar{n}+\Bar{m};0},\notag\\
    &[L_{m;0},\Bar{L}_{\Bar{n};0}]=0,\notag\\
    &[L_{m;0},H_{\Bar{r},r;0}]=\bigg(\frac{m}{2}-r\bigg)H_{\Bar{r},r+m;0},\notag\\
    &[\Bar{L}_{\Bar{m};0},H_{\Bar{r},r;0}]=\bigg(\frac{\Bar{m}}{2}-\Bar{r}\bigg)H_{\Bar{r}+\Bar{m},r;0},\notag\\
    &[H_{\Bar{s},s;0},H_{\Bar{r},r;0}]=\bigg((r-s)\Bar{L}_{\Bar{s}+\Bar{r};0}+(\Bar{r}-\Bar{s})L_{s+r;0}\bigg),
\end{align}
which is the representation used in \cite{Strominger:2026yrh}. $L_{0;0}$ and $\Bar{L}_{0;0}$ generate the Cartan subalgebra of $\mathfrak{so}(2,2)\subset \mathfrak{so}(3,2)$: Their linear combinations generate dilatations and a rotation. To draw easy comparison with the way the conformal algebra is usually written, we switch to a more familiar basis.
\begin{align}\label{sp4familiar}
  &P_0=-\sqrt{2}H_{\frac{1}{2},\frac{1}{2};0},P_1=i(L_{1;0}+\Bar{L}_{1;0}),P_2=\Bar{L}_{1;0}-L_{1;0},\notag\\
  &K_0=-\sqrt{2}H_{-\frac{1}{2},-\frac{1}{2};0},K_1=-i(L_{-1;0}+\Bar{L}_{-1;0}),K_2=-(L_{-1;0}-\Bar{L}_{-1;0}),\notag\\
  &J_{01}=-\frac{1}{\sqrt{2}}(H_{-\frac{1}{2},\frac{1}{2};0}+H_{\frac{1}{2},-\frac{1}{2};0}),J_{02}=\frac{-i}{\sqrt{2}}(H_{-\frac{1}{2},\frac{1}{2};0}-H_{\frac{1}{2},-\frac{1}{2};0}),J_{12}=L_{0;0}-\Bar{L}_{0;0},\notag\\
  &D=-i(L_{0;0}+\Bar{L}_{0;0}).
\end{align}
One can then check that,
\begin{align}\label{confAlgebra}
    &[P_\mu,P_{\nu}]=[K_{\mu},K_{\nu}]=0,\notag\\
    &[J_{\mu\nu},J_{\rho\sigma}]=i\bigg(\eta_{\mu\rho}J_{\nu\sigma}-\eta_{\nu\rho}J_{\mu\sigma}-\eta_{\mu\sigma}J_{\nu\rho}+\eta_{\nu\sigma}J_{\mu\rho}\bigg),\notag\\
    &[J_{\mu\nu},P_{\rho}]=i\bigg(\eta_{\mu\rho}P_{\nu}-\eta_{\nu\rho}P_{\mu}\bigg),\notag\\
    &[J_{\mu\nu},K_{\rho}]=i\bigg(\eta_{\mu\rho}K_{\nu}-\eta_{\nu\rho}K_{\mu}\bigg),\notag\\
    &[D,P_\mu]=iP_\mu,[D,K_\mu]=-iK_\mu,\notag\\
    &[P_\mu,K_\nu]=2i(\eta_{\mu\nu}D-J_{\mu\nu}).
\end{align}
As for the supersymmetry generators, consider the following modes,
\begin{align}\label{mathcalQSNeq1}
    \mathcal{Q}_{r;k}=i^kG^{1+\frac{k}{2}}_{-\frac{k}{2},r+\frac{k}{2}},\mathcal{S}_{\Bar{r};k}=i^kG^{\frac{3}{2}+\frac{k}{2}}_{\Bar{r}-\frac{k}{2},\frac{k}{2}}.
\end{align}
These are global charges for $k=0$ and $r,\Bar{r}\in\{-\frac{1}{2},\frac{1}{2}\}$. These quantities satisfy,
\begin{align}
    &\{\mathcal{Q}_{r;k},\mathcal{Q}_{s;l}\}=-2i L_{r+s,k+l},\{\mathcal{S}_{\Bar{r};k},\mathcal{S}_{\Bar{s};l}\}=2i \Bar{L}_{\Bar{r}+\Bar{s};k+l},\notag\\
    &\{\mathcal{Q}_{r;k},\mathcal{S}_{\Bar{r};l}\}=\sqrt{2}iH_{\Bar{r},r;k+l}.
\end{align}
In the usual basis we find the following expressions for the global modes:
\begin{align}
    &Q_{\downarrow}=\frac{1}{\sqrt{2}}\bigg(-\mathcal{Q}_{\frac{1}{2};0}-i \mathcal{S}_{\frac{1}{2};0}\bigg),Q_{\uparrow}=\frac{1}{\sqrt{2}}\bigg(i \mathcal{Q}_{\frac{1}{2};0}+\mathcal{S}_{\frac{1}{2};0}\bigg),\notag\\
    &S_{\downarrow}=\frac{1}{\sqrt{2}}\bigg(i \mathcal{Q}_{-\frac{1}{2};0}+\mathcal{S}_{-\frac{1}{2};0}\bigg),S_{\uparrow}=\frac{1}{\sqrt{2}}\bigg(-\mathcal{Q}_{-\frac{1}{2};0}-i \mathcal{S}_{-\frac{1}{2};0}\bigg).
\end{align}
One can then check that the correct relations hold:
\begin{align}\label{QandSNeq1}
    &\{Q_a,Q_b\}=P_{ab},\{S_a,S_b\}=K_{ab},\notag\\
    &\{Q_a,S_b\}=\epsilon_{ab}D-\frac{1}{2}\epsilon^{\mu\nu\rho}(\sigma_{\mu})_{ab}J_{\nu\rho},\notag\\
    &[P_{\mu},S_a]=i(\sigma_\mu)_a^b Q_b, [K_{\mu},Q_{a}]=i(\sigma_\mu)_a^b S_b,\notag\\
    &[D,Q_a]=\frac{i}{2}Q_a,[D,S_a]=-\frac{i}{2}S_a.
\end{align}
Therefore, \eqref{confAlgebra} and \eqref{QandSNeq1} define the $\mathcal{N}=1$ superconformal algebra $\mathfrak{osp}(1|4)$ which completes the proof.
\end{proof}
\subsection{The $\mathfrak{sbms}_3$ subalgebra}\label{subsec:Neq1sbms3}
Let us proceed to our next claim.
\begin{proposition}
    The Cordova-Shao algebra \cite{Cordova:2018ygx} and its supersymmetric counterpart \cite{S:2026dsj} are contained in \eqref{LLambdaw1infinity}.
\end{proposition}
\begin{proof}
For the Cordova-Shao operators \cite{Cordova:2018ygx} we define,
\begin{align}\label{CordovaShao}
    &M_n=-i^n w^{\frac{n+3}{2}}_{-\frac{n+1}{2},\frac{n-1}{2}},\notag\\
    &\mathcal{N}_n=-i^n\bigg(w^{1+\frac{n}{2}}_{-\frac{n}{2},\frac{n}{2}}+w^{2+\frac{n}{2}}_{-\frac{n}{2},\frac{n}{2}}\bigg),\notag\\
    &\mathcal{K}_n=i^{n-1}\bigg(-w^{1+\frac{n}{2}}_{-\frac{n}{2},\frac{n}{2}}+w^{2+\frac{n}{2}}_{-\frac{n}{2},\frac{n}{2}}\bigg).
\end{align}
It was shown in \cite{Strominger:2026yrh} by substituting in the $\mathcal{L}_{\Lambda=-1}w_{1+\infty}$ algebra \eqref{LLambdaw1infinity}, that these are indeed the generators of the Cordova-Shao algebra.
For the supersymmetric light-ray operator \cite{S:2026dsj} we find,
\begin{align}\label{susylightrayNeq1modes}
    F_r=-i^{r+\frac{1}{2}}G^{\frac{5}{4}+\frac{r}{2}}_{-\frac{1}{4}-\frac{r}{2},-\frac{1}{4}+\frac{r}{2}}.
\end{align}
Let us check that this is consistent with the algebra we derived in \cite{S:2026dsj}. We begin with the defining relation of light-ray supersymmetry. Using \eqref{LLambdaw1infinity} with $\Lambda=-1$ and the definitions \eqref{CordovaShao}, we find,
\begin{align}\label{lightraysusyrelationNeq1}
    \{F_r,F_s\}=i^{r+s+1}\{G^{\frac{5}{4}+\frac{r}{2}}_{-\frac{1}{4}-\frac{r}{2},-\frac{1}{4}+\frac{r}{2}},G^{\frac{5}{4}+\frac{s}{2}}_{-\frac{1}{4}-\frac{s}{2},-\frac{1}{4}+\frac{s}{2}}\}=-2i^{r+s}w^{\frac{3+r+s}{2}}_{-\frac{r+s+1}{2},\frac{r+s-1}{2}}=2 M_{r+s},
\end{align}
which is exactly the relation derived in \cite{S:2026dsj}: The supersymmetric light-ray operator is the square root of the averaged null energy operator. As for the remaining commutators, we find,
\begin{align}
   &[M_n,F_r]=0,\notag\\
   &[\mathcal{K}_n,F_r]=-\frac{i}{2}F_{r+n},\notag\\
   &[\mathcal{N}_n,F_r]=-rF_{r+n},
\end{align}
which perfectly agree with the results presented in \cite{S:2026dsj}. The remaining bosonic commutators were found to be consistent with \cite{Cordova:2018ygx} in \cite{Strominger:2026yrh}. Thus, $\{M_n,\mathcal{K}_n,\mathcal{N}_n,F_r\}$ form a sub-algebra of \eqref{LLambdaw1infinity} with $\Lambda=-1$. Defining the linear combination $l_n=\mathcal{N}_n+i n\mathcal{K}_n$, we find that the $\mathcal{N}=1$ $\mathfrak{bms}_3$ algebra is obeyed by $\{M_n, F_r, l_n\}$.
\end{proof} 
\subsection{The lowest weight modes}\label{subsec:LowestWeights}
Therefore, \eqref{LLambdaw1infinity} contains the $\mathcal{N}=1$ superconformal algebra $\mathfrak{osp}(1|4)$ and a $\mathcal{N}=1$ $\mathfrak{sbms}_3$ algebra. Setting $\Lambda=-1$ we have,
\begin{align}\label{LLambdaw1infinityLambda-1}
    &[w^p_{\Bar{m},m},w^q_{\Bar{n},n}]=\big(\Bar{m}(q-1)-\Bar{n}(p-1)\big)w^{p+q-2}_{\Bar{m}+\Bar{n},m+n}+\big(m(q-2)-n(p-2)\big)w^{p+q-1}_{\Bar{m}+\Bar{n},m+n},\notag\\
    &[w^{p}_{\Bar{m},m},G^{q}_{\Bar{r},r}]=\big(\Bar{m}(q-1)-\Bar{r}(p-1)\big)G^{p+q-2}_{\Bar{m}+\Bar{r},m+r}+\big(m(q-\frac{3}{2})-r(p-2)\big)G^{p+q-1}_{\Bar{m}+\Bar{r},m+r},\notag\\
    &\{G^p_{\Bar{r},r},G^{q}_{\Bar{s},s}\}=2i w^{p+q-1}_{\Bar{r}+\Bar{s},r+s}. 
\end{align}
The lower indices $\Bar{m},m$ represent the eigenvalue of $w_{\Bar{m},m}^p$ under the $\mathfrak{so}(2,2)\subset \mathfrak{so}(3,2)$ Cartan generators $\Bar{L}_{0;0}$ and $L_{0;0}$.
\begin{align}
    &[L_{0;0},w_{\Bar{m},m}^p]=-m w^p_{\Bar{m},m},\notag\\
    &[\Bar{L}_{0;0},w_{\Bar{m},m}^p]=-\Bar{m}w^p_{\Bar{m},m}.
\end{align}
These are analogous to the left and right dimensions of these modes. Similarly, the indices $r,\Bar{r}$ in $G^q_{\Bar{r},r}$ represent their eigenvalues under $L_0$ and $\Bar{L}_0$.
\begin{align}
    &[L_{0;0},G^q_{\Bar{r},r}]=-rG^q_{\Bar{r},r},\notag\\
    &[\Bar{L}_{0;0},G^q_{\Bar{r},r}]=-\Bar{r}G^q_{\Bar{r},r}.
\end{align}
The question now is whether we can make sense of \eqref{LLambdaw1infinityLambda-1} beyond the global superconformal algebra and the algebra of $\{M_n,\mathcal{K}_n,\mathcal{N}_n,F_r\}$.

For a fixed value of $p$, $w^p_{1-p,p-2}$ forms a lowest weight state of $\mathfrak{sl}(2)\times\mathfrak{sl}(2)\cong \mathfrak{so}(2,2)$ since it is annihilated by $L_{-1;0}$ and $\Bar{L}_{-1;0}$,
\begin{align}
    [L_{-1;0},w^p_{1-p,p-2}]=[\Bar{L}_{-1;0},w^p_{1-p,p-2}]=0.
\end{align}
Similarly, for a fixed $q$, $G^q_{1-q,q-\frac{3}{2}}$ is a lowest weight state as well.
\begin{align}
    [L_{-1;0},G^q_{1-q,q-\frac{3}{2}}]=[\Bar{L}_{-1;0},G^q_{1-q,q-\frac{3}{2}}]=0.
\end{align}
Thus, the supersymmetric pair,
\begin{align}
    \{w^{p}_{1-p,p-2},G^q_{1-q,q-\frac{3}{2}}\},
\end{align}
are lowest weight states of the $\mathfrak{so}(2,2)$ sub-algebra. Up to a phase\footnote{More precisely, $w^p_{1-p,p-2}=i^{1-2p}M_{2p-3}$ and $G^q_{1-q,q-\frac{3}{2}}=i^{-2q}F_{2q-\frac{5}{2}}$.}, these quantities are the same as,
\begin{align}
    \{M_{2p-3},F_{2q-\frac{5}{2}}\},
\end{align}
which are the modes of the supersymmetric light-ray operator defined in \cite{S:2026dsj} and the averaged null energy operator. Since $M_{n}$ can be obtained by an anti-commutator of $F_{r}$, what we wish to show now is that acting on $F_{r}$ with the superconformal generators, results in an infinite set of modes that obey the $\mathcal{L}_{\Lambda}w_{1+\infty}$ algebra with $\Lambda=-1$.
\subsection{The orbit of light-ray supersymmetry}
In this subsection, we will prove that starting with the supersymmetric light ray operator \eqref{susylightrayNeq1modes}, we can generate the entire $\mathcal{L}_{\Lambda}w_{1+\infty}$ algebra \eqref{LLambdaw1infinityLambda-1}. We show this by acting on it with the conformal generators, generating it's orbit. Our first class of generators satisfy,
\begin{align}
    &[L_{-1;0},F_{2q-\frac{5}{2}}]=[\Bar{L}_{-1;0},F_{2q-\frac{5}{2}}]=0,\notag\\
    &[L_{0;0},F_{2q-\frac{5}{2}}]=\bigg(\frac{3}{2}-q\bigg)F_{2q-\frac{5}{2}}, [\Bar{L}_{0;0},F_{2q-\frac{5}{2}}]=(q-1)F_{2q-\frac{5}{2}}.
\end{align}
These do not generate any new light-ray operator modes. Of course, the first line is simply the statement of $F_{2q-\frac{5}{2}}$ being lowest weight states whereas the second is simply it's eigenvalues under the Cartan subalgebra. The next class of bosonic generators do generate new elements of the algebra. $L_{1;0}$ and $\Bar{L}_{1;0}$ increase the weights $(\Bar{h},h)\to (\Bar{h},h+1)$ and $(\Bar{h}+1,h)$ respectively.
\begin{align}
    &[L_{1;0},F_{2q-\frac{5}{2}}]=-(i^{2q})(2q-3)G^q_{1-q,q-\frac{1}{2}},\notag\\
    &[\Bar{L}_{1;0},F_{2q-\frac{5}{2}}]=2i^{2q}(q-1)G^q_{2-q,q-\frac{3}{2}}.
\end{align}
Using these successively, we can for a given value of $q$, generate generators with different $(h,\Bar{h})$. However, similar to what was discussed in \cite{Strominger:2026yrh}, one can encounter potential obstructions. For a generator $G^q_{\Bar{r},r}$ we have,
\begin{align}\label{LandLbaronG}
    &[L_{1;0},G^q_{\Bar{r},r}]=\bigg(\frac{3}{2}-q-r\bigg)G^{q}_{\Bar{r},r+1},\notag\\
    &[\Bar{L}_{1;0},G^q_{\Bar{r},r}]=(q-\Bar{r}-1)G^q_{\Bar{r}+1,r}.
\end{align}
Thus, when $q=\frac{3}{2}-r$ or $q=\Bar{r}+1$, we cannot use these generators to raise the weights. Thus, we need to show that using the other conformal generators suffices to produce modes which saturate these conditions. There is a simple way to show this. In \cite{Strominger:2026yrh}, it was shown that every $w^p_{\Bar{m},m}$ satisfying the wedge condition,
\begin{align}
    p+\Bar{m}\ge 1, m-p\ge -2,
\end{align}
can be generated just by the ANEC operator modes $M_{2p-3}$. Thus, if we show that every $G^q_{\Bar{r},r}$ can be obtained acting on $w^p_{\Bar{m},m}$ with the global fermionic generators, our proof of \eqref{LLambdaw1infinityLambda-1} is complete.
\begin{proposition}
    There exist modes $G^p_{\Bar{m},m}$ in the supersymmetric wedge,
\begin{align}
    p+\Bar{m}\ge 1, m-p\ge -\frac{3}{2}.
\end{align}
The bosonic and fermionic wedges are shown in figure \ref{fig:susywedge}.
\end{proposition}
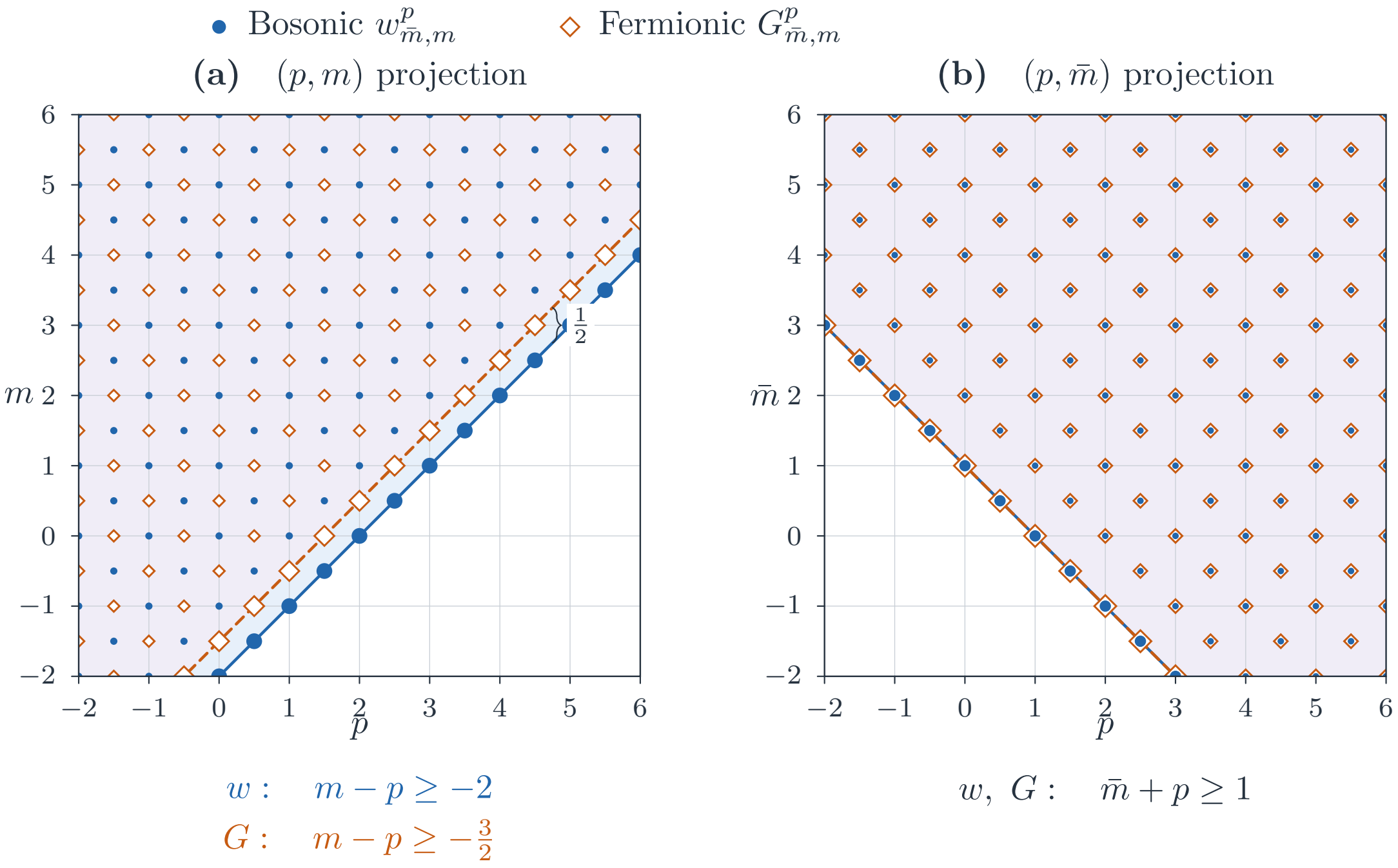
\begin{figure}
\centering
\begin{tikzpicture}[x=0.72cm,y=0.72cm,font=\small,line cap=round]

  \wmark{0.0}{7.25}{2.0pt}
  \node[anchor=west,text=ink] at (0.22,7.25)
    {Bosonic $w^p_{\bar m,m}$};
  \Gmark{5.0}{7.25}{2.7pt}
  \node[anchor=west,text=ink] at (5.22,7.25)
    {Fermionic $G^p_{\bar m,m}$};
  \begin{scope}
    \node[text=ink] at (2,6.55) {\textbf{(a)}\quad $(p,m)$ projection};
    \begin{scope}
      \clip (-2,-2) rectangle (6,6);

      \fill[bosonfill] (-2,-2) -- (0,-2) -- (6,4) -- (6,6) -- (-2,6) -- cycle;
      \fill[commonfill] (-2,-2) -- (-0.5,-2) -- (6,4.5) -- (6,6) -- (-2,6) -- cycle;
      \foreach \v in {-2,...,6}{
        \draw[gridline] (\v,-2) -- (\v,6);
        \draw[gridline] (-2,\v) -- (6,\v);
      }

      \draw[wboundary] (-2,-4) -- (6,4);
      \draw[Gboundary] (-2,-3.5) -- (6,4.5);

      \foreach \ip in {-4,...,12}{
        \pgfmathsetmacro{\pp}{\ip/2}
        \foreach \im in {-4,...,12}{
          \pgfmathsetmacro{\mm}{\im/2}
          \pgfmathtruncatemacro{\isw}{mod(abs(\ip-\im),2)==0}
          \pgfmathtruncatemacro{\wallowed}{\im>=\ip-4}
          \pgfmathtruncatemacro{\Gallowed}{\im>=\ip-3}
          \ifnum\isw=1
            \ifnum\wallowed=1
              \wmark{\pp}{\mm}{1.05pt}
            \fi
          \else
            \ifnum\Gallowed=1
              \Gmark{\pp}{\mm}{1.65pt}
            \fi
          \fi
        }
      }
      \foreach \ip in {0,...,12}{
        \pgfmathsetmacro{\pp}{\ip/2}
        \pgfmathsetmacro{\mm}{\pp-2}
        \wmark{\pp}{\mm}{2.3pt}
      }
      \foreach \ip in {-1,...,12}{
        \pgfmathsetmacro{\pp}{\ip/2}
        \pgfmathsetmacro{\mm}{\pp-1.5}
        \Gmark{\pp}{\mm}{2.9pt}
      }
    \end{scope}
    \plotframe{m}
    \draw[ink,decorate,decoration={brace,amplitude=2.5pt}]
      (4.75,3.25) -- (4.75,2.75)
      node[midway,right=4pt,fill=white,inner sep=1pt,font=\scriptsize]
      {$\tfrac12$};
    \node[anchor=north,text=boson] at (2,-3.23)
      {$w:\quad m-p\geq -2$};
    \node[anchor=north,text=fermion] at (2,-3.85)
      {$G:\quad m-p\geq -\tfrac32$};
  \end{scope}

  \begin{scope}[xshift=7.65cm]
    \node[text=ink] at (2,6.55) {\textbf{(b)}\quad $(p,\bar m)$ projection};
    \begin{scope}
      \clip (-2,-2) rectangle (6,6);
      \fill[commonfill] (-2,3) -- (3,-2) -- (6,-2) -- (6,6) -- (-2,6) -- cycle;
      \foreach \v in {-2,...,6}{
        \draw[gridline] (\v,-2) -- (\v,6);
        \draw[gridline] (-2,\v) -- (6,\v);
      }
      \draw[wboundary] (-2,3) -- (6,-5);
      \draw[Gboundary] (-2,3) -- (6,-5);
      \foreach \ip in {-4,...,12}{
        \pgfmathsetmacro{\pp}{\ip/2}
        \foreach \ib in {-4,...,12}{
          \pgfmathsetmacro{\bb}{\ib/2}
          \pgfmathtruncatemacro{\parityok}{mod(abs(\ip+\ib),2)==0}
          \pgfmathtruncatemacro{\allowed}{\ib+\ip>=2}
          \ifnum\parityok=1
            \ifnum\allowed=1
              \bothmark{\pp}{\bb}{2.0pt}
            \fi
          \fi
        }
      }
      \foreach \ip in {-4,...,6}{
        \pgfmathsetmacro{\pp}{\ip/2}
        \pgfmathsetmacro{\bb}{1-\pp}
        \Gmark{\pp}{\bb}{3.2pt}
        \wmark{\pp}{\bb}{1.65pt}
      }
    \end{scope}
    \plotframe{\bar m}
    \node[anchor=north,text=ink] at (2,-3.23)
      {$w,\ G:\quad \bar m+p\geq 1$};
    \node[anchor=north,text=ink,font=\scriptsize] at (2,-3.85)
      {};
  \end{scope}
\end{tikzpicture}
\caption{The Bosonic and Fermionic Wedges. Using the superconformal generators, one can reach any of the lattice points in the shaded regions. The edges of the wedges are the Fourier modes of the ANEC operator $\displaystyle w^p_{1-p,\,p-2}$ and those of it's ``square root" $\displaystyle G^p_{1-p,\,p-\frac32}$ corresponding to the supersymmetric light-ray operator. These saturate both the bounds.}
    \label{fig:susywedge}
\end{figure}
\begin{proof} 
Consider the action of the global supersymmetry and special superconformal symmetry generators.
\begin{align}
    &[\mathcal{Q}_{r;0},w^p_{\Bar{m},m}]=\big(r(p-2)+\frac{m}{2}\big)G^p_{\Bar{m},m+r},\notag\\
    &[\mathcal{S}_{\Bar{r};0},w^p_{\Bar{m},m}]=\big(\Bar{r}(p-1)-\frac{\Bar{m}}{2}\big)G^{p-\frac{1}{2}}_{\Bar{m}+\Bar{r},m}.
\end{align}
\underline{\textit{Case 1}}: $p\in \mathbb{Z}$.\\
Consider,
\begin{align}
    &[\mathcal{Q}_{\frac{1}{2};0},w^p_{\Bar{m},m-\frac{1}{2}}]=\frac{1}{4}(-5+2m+2p)G^p_{\Bar{m},m},\notag\\
    &[\mathcal{Q}_{-\frac{1}{2};0},w^{p}_{\Bar{m},m+\frac{1}{2}}]=\frac{1}{4}(5+2m-2p)G^p_{\Bar{m},m}.
\end{align}
Therefore,
\begin{align}
    &G^p_{\Bar{m},m}=\frac{4}{2(m+p)-5}[\mathcal{Q}_{\frac{1}{2};0},w^p_{\Bar{m},m-\frac{1}{2}}],\notag\\
    &G^p_{\Bar{m},m}=\frac{4}{2(m-p)+5}[\mathcal{Q}_{-\frac{1}{2};0},w^{p}_{\Bar{m},m+\frac{1}{2}}].
\end{align}
The only way both formulae do not work is when,
\begin{align}
    2(m+p)-5=0, 2(m-p)=-5\implies m=0,p=\frac{5}{2}.
\end{align}
However, we are considering $p\in\mathbb{Z}$ and thus, at least one of these two operations lets us obtain $G^p_{\Bar{m},m}$. Further, we have $m-p=-\frac{5}{2}$ in this case which is anyway outside the fermionic wedge. It is important to note that the wedge conditions on $w^{p}_{\Bar{m},m-\frac{1}{2}}$ and $w^{p}_{\Bar{m},m+\frac{1}{2}}$ both translate into the requirements that\footnote{Naively, constructing $G^p_{\Bar{m},m}$ from $w^p_{\Bar{m},m+\frac{1}{2}}$ appears to give the weaker wedge condition $m-p\ge -5/2$. However, the coefficient $2(m-p)+5$ vanishes when $m-p=-\frac{5}{2}$ so the wedge condition is indeed $m-p\ge -\frac{3}{2}$.},
\begin{align}
    p+\Bar{m}\ge 1, m-p\ge -\frac{3}{2},
\end{align}
which is the supersymmetric wedge.\\
\underline{\textit{Case 2}}: $p\in \mathbb{Z}+\frac{1}{2}$.\\
Now we consider,
\begin{align}
    &[\mathcal{S}_{\frac{1}{2};0},w^{p+\frac{1}{2}}_{\Bar{m}-\frac{1}{2},m}]=\frac{(p-\Bar{m})}{2}G^p_{\Bar{m},m},\notag\\
    &[\mathcal{S}_{-\frac{1}{2};0},w^{p+\frac{1}{2}}_{\Bar{m}+\frac{1}{2},m}]=-\frac{(p+\Bar{m})}{2}G^p_{\Bar{m},m}.
\end{align}
Thus,
\begin{align}
    &G^p_{\Bar{m},m}=\frac{2}{p-\Bar{m}}[\mathcal{S}_{\frac{1}{2};0},w^{p+\frac{1}{2}}_{\Bar{m}-\frac{1}{2},m}],\notag\\
    &G^p_{\Bar{m},m}=-\frac{2}{p+\Bar{m}}[\mathcal{S}_{-\frac{1}{2};0},w^{p+\frac{1}{2}}_{\Bar{m}+\frac{1}{2},m}].
\end{align}
Both these formulae cease to work when $p=\Bar{m}=0$ but by construction, $p\in\mathbb{Z}+\frac{1}{2}$. Further, we are interested in the wedge $\Bar{m}+p\ge 1$ which excludes this case. Thus, we can construct $G^p_{\Bar{m},m}$ for $p\in\mathbb{Z}+\frac{1}{2}$. Note that the wedge condition on the bosonic generators also implies the same supersymmetric wedge condition.\\
Therefore, the existence of the modes $w^p_{\Bar{m},m}$ in the wedge $p+\Bar{m}\ge 1,m-p\ge -2$ along with global supersymmetry yields a canonical construction of the infinite dimensional fermionic modes $G^p_{\Bar{m},m}$ in the supersymmetric wedge $p+\Bar{m}\ge 1,m-p\ge -\frac{3}{2}$ shown in figure \ref{fig:susywedge}. The ranges of the indices of the generators, found using the lowest weight states, is provided in table \ref{tab:Ranges1}.
\begin{table}[htbp]
    \centering
    \caption{The range of indices for $w^p_{\Bar{m},m}$ and $G^p_{\Bar{m},m}$ within the wedges in figure \ref{fig:susywedge}.}
    \label{tab:Ranges1}
    \renewcommand{\arraystretch}{1.3}
    \setlength{\tabcolsep}{12pt}
    \begin{tabular}{|c|c|c|c|}
        \hline
        \textbf{Operator} & $p$ & $m$ & $\bar m$ \\
        \hline
        \multirow{2}{*}{$w^p_{\bar m,m}$}
          & $\mathbb Z$          & $\mathbb Z$          & $\mathbb Z$          \\
        \cline{2-4}
          & $\mathbb Z+\tfrac12$ & $\mathbb Z+\tfrac12$ & $\mathbb Z+\tfrac12$ \\
        \hline
        \multirow{2}{*}{$G^p_{\bar m,m}$}
          & $\mathbb Z$          & $\mathbb Z+\tfrac12$ & $\mathbb Z$          \\
        \cline{2-4}
          & $\mathbb Z+\tfrac12$ & $\mathbb Z$          & $\mathbb Z+\tfrac12$ \\
        \hline
    \end{tabular}
\end{table}
\\
This proves the existence of a supersymmetric $\mathcal{L}_{\Lambda=-1}\mathfrak{s}w_{1+\infty}$ \eqref{LLambdaw1infinityLambda-1} in $\mathcal{N}=1$ SCFT$_3$\footnote{As we discuss in appendix \ref{app:Closure}, this statement is understood with the closure assumption that the only low twist $(\tau\le 1)$ operators in the $\mathcal{N}=1$ SCFT$_3$ are the identity, stress tensor and the supersymmetry current.}. 
\end{proof}
\section{Extension to $\mathcal{N}=2$ Supersymmetry}\label{sec:Neq2}
We now generalize our construction to theories with $\mathcal{N}=2$ supersymmetry. The stress tensor multiplet consists of the supersymmetry current, stress tensor and the $R-$symmetry current. The latter is in the anti-symmetric representation of the $R-$symmetry group $SO(2)$, which is simply a singlet by virtue of the Levi-Civita symbol. In \cite{S:2026dsj}, the supersymmetric $\mathcal{N}=2$ $\mathfrak{sbms}_3$ superalgebra generated by the Cordova-Shao operators, the light-ray supersymmetry operator and the $R-$symmetry light-ray operator was constructed. Here, we construct its superconformal completion. The main distinction from our $\mathcal{N}=1$ analysis is the presence of an additional infinite tower of modes $V^p_{\Bar{m},m}$ with the lowest weight state being related to the Fourier modes of the $R-$symmetry light ray operator. This will also modify the anti-commutator of the fermionic $(G^I)^p_{\Bar{m},m}$ generators. We will show that these modes obey the following algebra \cite{Tropper:2024evi},
\footnotesize
\begin{align}\label{LLambdaw1infinityNeq2}
    &[w^p_{\Bar{m},m},w^q_{\Bar{n},n}]=\big(\Bar{m}(q-1)-\Bar{n}(p-1)\big)w^{p+q-2}_{\Bar{m}+\Bar{n},m+n}-\Lambda\big(m(q-2)-n(p-2)\big)w^{p+q-1}_{\Bar{m}+\Bar{n},m+n},\notag\\
    &[w^{p}_{\Bar{m},m},(G^I)^{q}_{\Bar{r},r}]=\big(\Bar{m}(q-1)-\Bar{r}(p-1)\big)(G^I)^{p+q-2}_{\Bar{m}+\Bar{r},m+r}-\Lambda\big(m(q-\frac{3}{2})-r(p-2)\big)(G^I)^{p+q-1}_{\Bar{m}+\Bar{r},m+r},\notag\\
    &\{(G^I)^p_{\Bar{r},r},(G^J)^{q}_{\Bar{s},s}\}=2\sqrt{\Lambda}\delta^{IJ}w^{p+q-1}_{\Bar{r}+\Bar{s},r+s}+\sqrt{\Lambda}\epsilon^{IJ}\bigg((\Bar{r}(q-1)-\Bar{s}(p-1))V^{p+q-2}_{\Bar{r}+\Bar{s},r+s}-\Lambda(r(q-\frac{3}{2})-s(p-\frac{3}{2}))V^{p+q-1}_{\Bar{r}+\Bar{s},r+s}\bigg),\notag\\
    &[w_{\Bar{m},m}^{p},V^q_{\Bar{n},n}]=(\Bar{m}(q-1)-\Bar{n}(p-1))V^{p+q-2}_{\Bar{m}+\Bar{n},m+n}-\Lambda(m(q-1)-n(p-2))V^{p+q-1}_{\Bar{m}+\Bar{n},m+n},\notag\\
    &[(G^I)_{\Bar{m},m}^{p},V^q_{\Bar{n},n}]=2\epsilon^{I}_{~J}(G^{J})^{p+q-1}_{\Bar{m}+\Bar{n},m+n},\notag\\
    &[V^q_{\Bar{m},m},V^p_{\Bar{n},n}]=0.
 \end{align}
\normalsize
\subsection{The superconformal algebra}
\begin{proposition}
    The $\mathcal{N}=2$ global superconformal algebra $\mathfrak{osp}(2|4)$ is contained in \eqref{LLambdaw1infinityNeq2} with $\Lambda=-1$.
\end{proposition}
\begin{proof}
    The $\mathfrak{sp}(4)$ generators are constructed exactly as in \eqref{Neq1SCFTgeneraatorsHLLbar} and obey \eqref{sp4LLbarH} which in a more familiar basis is \eqref{sp4familiar}. The supersymmetry generators are identical to those in \eqref{mathcalQSNeq1}, just with an extra $SO(2)$ $R-$symmetry index.
\begin{align}\label{mathcalQSNeq2}
    \mathcal{Q}^I_{r;k}=i^k(G^I)^{1+\frac{k}{2}}_{-\frac{k}{2},r+\frac{k}{2}},(\mathcal{S}^I)_{\Bar{r};k}=i^k(G^I)^{\frac{3}{2}+\frac{k}{2}}_{\Bar{r}-\frac{k}{2},\frac{k}{2}}.
\end{align}
These are global charges for $k=0$ and $r,\Bar{r}\in\{-\frac{1}{2},\frac{1}{2}\}$. In the usual basis, we find the following expressions for the global supersymmetry and special superconformal symmetry generators.
\begin{align}\label{Neq2QandS}
    &Q^I_{\downarrow}=\frac{1}{\sqrt{2}}\bigg(-\mathcal{Q}^I_{\frac{1}{2};0}-i \mathcal{S}^I_{\frac{1}{2};0}\bigg),Q^I_{\uparrow}=\frac{1}{\sqrt{2}}\bigg(i \mathcal{Q}^I_{\frac{1}{2};0}+\mathcal{S}^I_{\frac{1}{2};0}\bigg),\notag\\
    &S^I_{\downarrow}=\frac{1}{\sqrt{2}}\bigg(i \mathcal{Q}^I_{-\frac{1}{2};0}+\mathcal{S}^I_{-\frac{1}{2};0}\bigg),S^I_{\uparrow}=\frac{1}{\sqrt{2}}\bigg(-\mathcal{Q}^I_{-\frac{1}{2};0}-i \mathcal{S}^I_{-\frac{1}{2};0}\bigg).
\end{align}
In addition to these, we define the $R-$symmetry modes,
\begin{align}
    \rho_{k}=-\frac{i^k}{2}V^{1+\frac{k}{2}}_{-\frac{k}{2},\frac{k}{2}}.
\end{align}
It satisfies,
\begin{align}
    [\rho_k,\mathcal{Q}^I_{r;l}]=\epsilon^I_J \mathcal{Q}^J_{r;l+k},[\rho_k,\mathcal{S}^I_{r;l}]=\epsilon^I_J \mathcal{S}^J_{r;l+k}.
\end{align}
For $k=0$, this is the global $R-$symmetry generator which we simply denote $R$. It satisfies,
\begin{align}
    [R,Q_{a}^{I}]=\epsilon^I_J Q_{a}^J, [R,S_{a}^{I}]=\epsilon^I_J S_a^J.
\end{align}
$R$ is a global $SO(2)$ generator and thus commutes with itself. The remaining anti-commutation relations that define the $\mathcal{N}=2$ superconformal algebra are,
\begin{align}
    &\{Q^I_a,Q^J_b\}=\delta^{IJ}P_{ab},\{S^I_a,S^J_b\}=\delta^{IJ}K_{ab},\notag\\
    &\{Q^I_a, S^J_b\}=\delta^{IJ}\bigg(\epsilon_{ab}D-\frac{1}{2}\epsilon^{\mu\nu\rho}(\sigma_{\mu})_{ab}J_{\nu\rho}\bigg)+i \epsilon^{IJ}\epsilon_{ab}R.
\end{align}
Along with the $\mathfrak{sp}(4)$ commutation relations and the $R-$charge identities, this defines the $\mathfrak{osp}(2|4)$ algebra.
\end{proof}
\subsection{The $\mathcal{N}=2$ $\mathfrak{sbms}_3$ subalgebra}
We proceed now to our next claim.
\begin{proposition}
    The algebra \eqref{LLambdaw1infinityNeq2} with $\Lambda=-1$ contains a $\mathcal{N}=2$ $\mathfrak{sbms}_3$ subalgebra.
\end{proposition}
\begin{proof}
The construction starts out similar to in \eqref{CordovaShao} and \eqref{susylightrayNeq1modes}, just with an additional index for the fermionic modes.
\begin{align}
    &M_n=-i^n w^{\frac{n+3}{2}}_{-\frac{n+1}{2},\frac{n-1}{2}},\notag\\
    &\mathcal{N}_n=-i^n\bigg(w^{1+\frac{n}{2}}_{-\frac{n}{2},\frac{n}{2}}+w^{2+\frac{n}{2}}_{-\frac{n}{2},\frac{n}{2}}\bigg),\notag\\
    &\mathcal{K}_n=i^{n-1}\bigg(-w^{1+\frac{n}{2}}_{-\frac{n}{2},\frac{n}{2}}+w^{2+\frac{n}{2}}_{-\frac{n}{2},\frac{n}{2}}\bigg)\notag\\&F_r^I=-i^{r+\frac{1}{2}}(G^I)^{\frac{5}{4}+\frac{r}{2}}_{-\frac{1}{4}-\frac{r}{2},-\frac{1}{4}+\frac{r}{2}}.
\end{align}
In addition to these operators, we define the modes associated to the $R-$symmetry current $V^p_{\Bar{m},m}$ out of which the modes of the $R-$symmetry current are given by,
\begin{align}\label{rhon}
    \rho_n=-\frac{i^n}{2}V^{1+\frac{n}{2}}_{-\frac{n}{2},\frac{n}{2}}.
\end{align}
Let us now determine the (anti-)commutators of these modes. The commutation relations of $M_n,\mathcal{N}_n,\mathcal{K}_n$ remain the same as in $\mathcal{N}=1$ theories and the analysis in \cite{Strominger:2026yrh}. Let us thus test the light-ray supersymmetry equation. We have,
\begin{align}
    &\{F_r^I,F_s^J\}=i^{r+s+1}\{(G^I)^{\frac{5}{4}+\frac{r}{2}}_{-\frac{1}{4}-\frac{r}{2},-\frac{1}{4}+\frac{r}{2}},(G^J)^{\frac{5}{4}+\frac{s}{2}}_{-\frac{1}{4}-\frac{s}{2},-\frac{1}{4}+\frac{s}{2}}\}\notag\\
    &=-2\delta^{IJ}i^{r+s}w^{\frac{3+r+s}{2}}_{\frac{-1-r-s}{2},\frac{-1+r+s}{2}}+i^{r+s}\epsilon^{IJ}\bigg((\frac{1}{4}+\frac{r}{2})(-\frac{1}{4}-\frac{s}{2})-(-\frac{1}{4}-\frac{r}{2})(\frac{1}{4}+\frac{s}{2})\bigg)V^{\frac{1+r+s}{2}}_{\frac{-1-r-s}{2},\frac{-1+r+s}{2}}\notag\\&+i^{r+s}\epsilon^{IJ}\bigg(-\big(-\frac{1}{4}+\frac{s}{2}\big)\big(-\frac{1}{4}+\frac{r}{2}\big)+\big(-\frac{1}{4}+\frac{s}{2}\big)\big(-\frac{1}{4}+\frac{r}{2}\big)\bigg)V^{\frac{3}{2}+\frac{r+s}{2}}_{\frac{-1-r-s}{2},\frac{-1+r+s}{2}}\notag\\&=+2\delta^{IJ} M_{r+s}.
\end{align}
Thus, we see that the $\epsilon^{IJ}$ contribution to the anticommutator of $G^p_{\Bar{m},m}$ nicely cancels out yielding the correct defining relation of $\mathcal{N}=2$ light-ray supersymmetry equation \cite{S:2026dsj}. Finally, the remaining commutation relations are,
\begin{align}
    &[M_n,F_r^I]=0,\notag\\
    &[\mathcal{K}_n,F_r^I]=-\frac{i}{2}F_{r+n}^I,\notag\\
    &[\mathcal{N}_n,F_r^I]=-r F^I_{r+n},\notag\\
    &[\mathcal{K}_m,\rho_n]=0,\notag\\
    &[\mathcal{N}_m,\rho_n]=-n\rho_{n+m},\notag\\
    &[\rho_n,F_r^I]= \epsilon^I_J F_{r+n}^J,
\end{align}
which are perfectly consistent with the algebra derived in \cite{S:2026dsj}.
\end{proof}
\subsection{The lowest weight modes}
What are the lowest weight states of the algebra \eqref{LLambdaw1infinityNeq2}? In addition to the modes that correspond to the ANEC and light-ray supersymmetry operators which are $w^p_{1-p,p-2}$ and $(G^I)^p_{1-p,p-\frac{3}{2}}$ respectively, we expect an additional set of Fourier modes corresponding to the light transform of the $R-$symmetry current. In the algebra \eqref{LLambdaw1infinityNeq2}, the lower indices $\Bar{m}$ and $m$ denote the eigenvalues of the generators under $\Bar{L}_{0;0}$ and $L_{0;0}$ (defined in \eqref{Neq1SCFTgeneraatorsHLLbar}) respectively. These (linear combinations thereof) correspond to the global dilatation and rotation generators and are the Cartan's of the $\mathfrak{so}(2,2)$ subgroup of the superconformal group. The lowest weight modes are those that commute with $L_{-1;0}$ and $\Bar{L}_{-1;0}$. For the $w^p_{\Bar{m},m}$ and $(G^I)^p_{\Bar{m},m}$, the modes that satisfy the lowest weight condition are,
\begin{align}
    &[L_{-1;0},w^p_{1-p,p-2}]=[\Bar{L}_{-1;0},w^p_{1-p,p-2}]=0,\notag\\
    &[L_{-1;0},(G^I)^p_{1-p,p-\frac{3}{2}}]=[\Bar{L}_{-1;0},(G^I)^p_{1-p,p-\frac{3}{2}}]=0.
\end{align}
As for the $V^p_{\Bar{m},m}$ generators, we find,
\begin{align}
    &[L_{-1;0},V^p_{1-p,p-1}]=[\Bar{L}_{-1;0},V^p_{1-p,p-1}]=0.
\end{align}
Up to a phase, this is equal to the $R-$symmetry light-ray operator modes \eqref{rhon}:
\begin{align}
    \rho_{2p-2}=\frac{i^{2p}}{2}V^{p}_{1-p,p-1}.
\end{align}
Therefore, the triplet,
\begin{align}
    \{w^p_{1-p,p-2},(G^I)^p_{1-p,p-\frac{3}{2}},V^p_{1-p,p-1}\},
\end{align}
are the lowest weight states of the $\Lambda=-1$ $\mathcal{N}=2$ $\mathcal{L}_{\Lambda}w_{1+\infty}$ algebra \eqref{LLambdaw1infinityNeq2}. Now, we need to show that their orbit under the $\mathcal{N}=2$ global superconformal group generates the entire algebra \eqref{LLambdaw1infinityNeq2}. 
\subsection{The construction of the $\mathcal{N}=2$ $\mathcal{L}_{\Lambda}\mathfrak{s}w_{1+\infty}$ algebra}
Our strategy is similar to the one we took for the $\mathcal{N}=1$ analysis. We show that the completeness of the $w^p_{\Bar{m},m}$ in the wedge $p+\Bar{m}\ge 1,m-p\ge -2$ with the global superconformal algebra can be used to construct $(G^I)^p_{\Bar{m},m}$ and $V^p_{\Bar{m},m}$ in appropriate wedges.
\begin{proposition}
    There exist fermionic modes $(G^I)^p_{\Bar{m},m}$ in the supersymmetric wedge,
\begin{align}
    p+\Bar{m}\ge 1, m-p\ge -\frac{3}{2},
\end{align}
and bosonic modes $V^p_{\Bar{m},m}$ in the $R-$symmetry wedge,
\begin{align}
    p+\Bar{m}\ge 1,m-p\ge -1.
\end{align}
The wedges are shown in figure \ref{fig:susywedgeNeq2}.
\end{proposition}
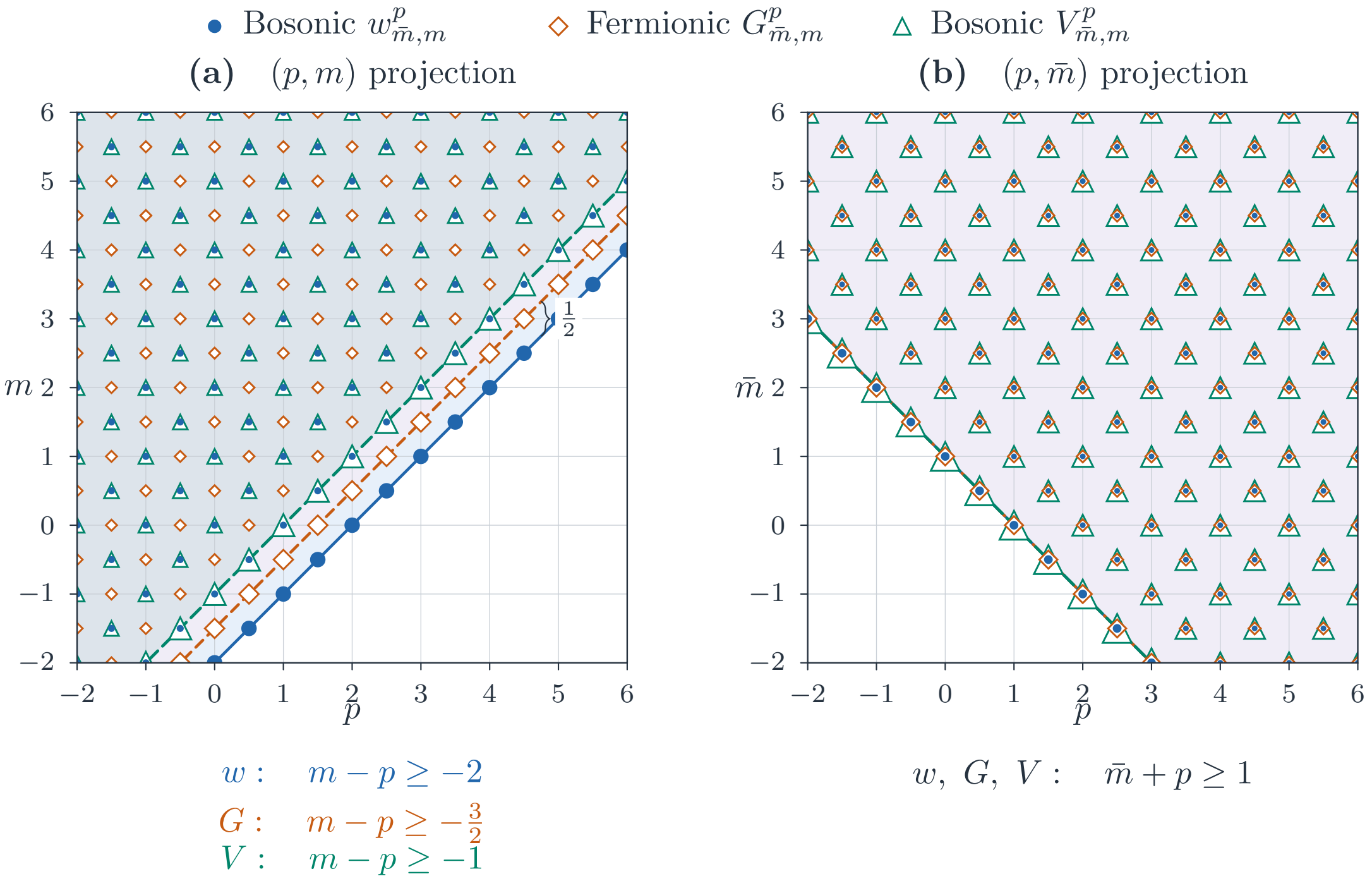
\begin{figure}
\centering
\begin{tikzpicture}[x=0.72cm,y=0.72cm,font=\small,line cap=round]

  \wmark{0.0}{7.25}{2.0pt}
  \node[anchor=west,text=ink] at (0.22,7.25)
    {Bosonic $w^p_{\bar m,m}$};
  \Gmark{5.0}{7.25}{2.7pt}
  \node[anchor=west,text=ink] at (5.22,7.25)
    {Fermionic $G^p_{\bar m,m}$};
  \Vmark{10.0}{7.25}{2.5pt}
  \node[anchor=west,text=ink] at (10.22,7.25)
    {Bosonic $V^p_{\bar m,m}$};

  \begin{scope}
    \node[text=ink] at (2,6.55)
      {\textbf{(a)}\quad $(p,m)$ projection};
    \begin{scope}
      \clip (-2,-2) rectangle (6,6);

      \fill[bosonfill]
        (-2,-2) -- (0,-2) -- (6,4) -- (6,6) -- (-2,6) -- cycle;
      \fill[commonfill]
        (-2,-2) -- (-0.5,-2) -- (6,4.5) -- (6,6) -- (-2,6) -- cycle;
      \fill[Vcolour,opacity=0.08]
        (-2,-2) -- (-1,-2) -- (6,5) -- (6,6) -- (-2,6) -- cycle;

      \foreach \v in {-2,...,6}{
        \draw[gridline] (\v,-2) -- (\v,6);
        \draw[gridline] (-2,\v) -- (6,\v);
      }

      \draw[wboundary] (-2,-4) -- (6,4);
      \draw[Gboundary] (-2,-3.5) -- (6,4.5);
      \draw[draw=Vcolour,line width=0.9pt,
            dash pattern=on 4pt off 2pt]
        (-2,-3) -- (6,5);

      \foreach \ip in {-4,...,12}{
        \pgfmathsetmacro{\pp}{\ip/2}
        \foreach \im in {-4,...,12}{
          \pgfmathsetmacro{\mm}{\im/2}
          \pgfmathtruncatemacro{\isw}{mod(abs(\ip-\im),2)==0}
          \pgfmathtruncatemacro{\wallowed}{\im>=\ip-4}
          \pgfmathtruncatemacro{\Gallowed}{\im>=\ip-3}
          \pgfmathtruncatemacro{\Vallowed}{\im>=\ip-2}
          \ifnum\isw=1
            \ifnum\Vallowed=1
              \Vmark{\pp}{\mm}{2.2pt}
            \fi
            \ifnum\wallowed=1
              \wmark{\pp}{\mm}{1.05pt}
            \fi
          \else
            \ifnum\Gallowed=1
              \Gmark{\pp}{\mm}{1.65pt}
            \fi
          \fi
        }
      }

      \foreach \ip in {0,...,12}{
        \pgfmathsetmacro{\pp}{\ip/2}
        \pgfmathsetmacro{\mm}{\pp-2}
        \wmark{\pp}{\mm}{2.3pt}
      }
      \foreach \ip in {-1,...,12}{
        \pgfmathsetmacro{\pp}{\ip/2}
        \pgfmathsetmacro{\mm}{\pp-1.5}
        \Gmark{\pp}{\mm}{2.9pt}
      }
      \foreach \ip in {-2,...,12}{
        \pgfmathsetmacro{\pp}{\ip/2}
        \pgfmathsetmacro{\mm}{\pp-1}
        \Vmark{\pp}{\mm}{3.3pt}
        \wmark{\pp}{\mm}{1.05pt}
      }
    \end{scope}
    \plotframe{m}

    \draw[ink,decorate,decoration={brace,amplitude=2.5pt}]
      (4.75,3.25) -- (4.75,2.75)
      node[midway,right=4pt,fill=white,inner sep=1pt,font=\scriptsize]
      {$\tfrac12$};

    \node[anchor=north,text=boson] at (2,-3.23)
      {$w:\quad m-p\geq -2$};
    \node[anchor=north,text=fermion] at (2,-3.85)
      {$G:\quad m-p\geq -\tfrac32$};
    \node[anchor=north,text=Vcolour] at (2,-4.47)
      {$V:\quad m-p\geq -1$};
  \end{scope}

  \begin{scope}[xshift=7.65cm]
    \node[text=ink] at (2,6.55)
      {\textbf{(b)}\quad $(p,\bar m)$ projection};
    \begin{scope}
      \clip (-2,-2) rectangle (6,6);

      \fill[commonfill]
        (-2,3) -- (3,-2) -- (6,-2) -- (6,6) -- (-2,6) -- cycle;
      \foreach \v in {-2,...,6}{
        \draw[gridline] (\v,-2) -- (\v,6);
        \draw[gridline] (-2,\v) -- (6,\v);
      }

      \draw[wboundary] (-2,3) -- (6,-5);
      \draw[Gboundary] (-2,3) -- (6,-5);
      \draw[draw=Vcolour,line width=0.9pt,
            dash pattern=on 4pt off 2pt]
        (-2,3) -- (6,-5);

      \foreach \ip in {-4,...,12}{
        \pgfmathsetmacro{\pp}{\ip/2}
        \foreach \ib in {-4,...,12}{
          \pgfmathsetmacro{\bb}{\ib/2}
          \pgfmathtruncatemacro{\parityok}{mod(abs(\ip+\ib),2)==0}
          \pgfmathtruncatemacro{\allowed}{\ib+\ip>=2}
          \ifnum\parityok=1
            \ifnum\allowed=1
              \Vmark{\pp}{\bb}{3.1pt}
              \Gmark{\pp}{\bb}{1.8pt}
              \wmark{\pp}{\bb}{0.85pt}
            \fi
          \fi
        }
      }

      \foreach \ip in {-4,...,6}{
        \pgfmathsetmacro{\pp}{\ip/2}
        \pgfmathsetmacro{\bb}{1-\pp}
        \Vmark{\pp}{\bb}{4.3pt}
        \Gmark{\pp}{\bb}{2.7pt}
        \wmark{\pp}{\bb}{1.3pt}
      }
    \end{scope}
    \plotframe{\bar m}
    \node[anchor=north,text=ink] at (2,-3.23)
      {$w,\ G,\ V:\quad \bar m+p\geq 1$};
  \end{scope}
\end{tikzpicture}
\caption{The bosonic and fermionic wedges. Circles, diamonds,
and triangles respectively denote $w^p_{\bar m,m}$, $G^p_{\bar m,m}$,
and $V^p_{\bar m,m}$. The modes saturating both wedge bounds are
$w^p_{1-p,p-2}$, $G^p_{1-p,p-\frac32}$, and
$V^p_{1-p,p-1}$. The first two correspond to Fourier modes of the ANEC operator and its supersymmetric light-ray ``square root'', respectively. The latter corresponds to the Fourier modes of the $R-$symmetry light-ray operator.}
\label{fig:susywedgeNeq2}
\end{figure}
\begin{proof}
    Consider the following relations for $p\in\mathbb{Z}$
    \begin{align}
        &(G^I)^p_{\Bar{m},m}=\frac{4}{2(m+p)-5}[\mathcal{Q}^I_{\frac{1}{2};0},w^p_{\Bar{m},m-\frac{1}{2}}],\notag\\
        &(G^I)^p_{\Bar{m},m}=\frac{4}{2(m-p)+5}[\mathcal{Q}^I_{-\frac{1}{2};0},w^p_{\Bar{m},m+\frac{1}{2}}].
    \end{align}
    This reconstructs $(G^I)^p_{\Bar{m},m}$ for $p\in\mathbb{Z}$ in the wedge $m-p\ge -\frac{3}{2}$. For $p\in\mathbb{Z}+\frac{1}{2}$, we instead construct,
    \begin{align}
        &(G^I)^p_{\Bar{m},m}=\frac{2}{p-\Bar{m}}[\mathcal{S}^I_{\frac{1}{2};0},w^{p+\frac{1}{2}}_{\Bar{m}-\frac{1}{2},m}],\notag\\
        &(G^I)^p_{\Bar{m},m}=-\frac{2}{p+\Bar{m}}[\mathcal{S}^I_{-\frac{1}{2};0},w^{p+\frac{1}{2}}_{\Bar{m}+\frac{1}{2},m}],
    \end{align}
    which reconstructs $(G^I)^p_{\Bar{m},m}$ for any half-integer $p$. The wedge conditions for all the above relations are,
    \begin{align}
        p+\Bar{m}\ge 1,m-p\ge -\frac{3}{2},
    \end{align}
    which is saturated by the light-ray supersymmetry operator $F_{2p-\frac{5}{2}}$.
    
    Next, we construct $V^{p}_{\Bar{m},m}$ from $G^q_{\Bar{n},n}$. We use the fact that the anti-symmetric part of the $\{G,G\}$ anti-commutator are the $V$ modes \eqref{LLambdaw1infinityNeq2}. Consider, for $p\in\mathbb{Z}+\frac{1}{2}$,
    \begin{align}\label{VfromG1}
        &\{\mathcal{Q}_{\frac{1}{2};0}^{2},(G^1)^p_{\Bar{m},m-\frac{1}{2}}\}=-\frac{i}{2}(p+m-2)V^p_{\Bar{m},m},\notag\\
        &\{\mathcal{Q}_{-\frac{1}{2};0}^{2},(G^1)^p_{\Bar{m},m+\frac{1}{2}}\}=-\frac{i}{2}(2+m-p)V^p_{\Bar{m},m}.
    \end{align}
    These anti-commutators vanish iff $m=0,p=2$ which is not possible since we are considering $p$ to be a half-integer. The wedge conditions on $G$ imply that $m-\frac{1}{2}-p\ge -\frac{3}{2}$ which gives,
    \begin{align}
        p+\Bar{m}\ge 1,m-p\ge -1,
    \end{align}
    which is what we claimed. For integer $p$, we instead construct the modes via,
    \begin{align}\label{VfromG2}
        &V^p_{\Bar{m},m}=-\frac{2i}{\Bar{m}-p}\{\mathcal{S}^2_{\frac{1}{2};0},(G^1)^{p+\frac{1}{2}}_{\Bar{m}-\frac{1}{2},m}\},\notag\\
        &V^p_{\Bar{m},m}=-\frac{2i}{\Bar{m}+p}\{\mathcal{S}^2_{-\frac{1}{2};0},(G^1)^{p+\frac{1}{2}}_{\Bar{m}+\frac{1}{2},m}\}.
    \end{align}
\end{proof}
The range of the indices of the modes is found using the lowest weight states and is provided in table \ref{tab:Ranges2}.
\begin{table}[htbp]
    \centering
    \caption{The range of the indices in $w^p_{\Bar{m},m},G^p_{\Bar{m},m}$ and $V^p_{\Bar{m},m}$ within the wedges in figure \ref{fig:susywedgeNeq2}.}
    \label{tab:Ranges2}
    \renewcommand{\arraystretch}{1.3}
    \setlength{\tabcolsep}{12pt}
    \begin{tabular}{|c|c|c|c|}
        \hline
        \textbf{Operator} & $p$ & $m$ & $\bar m$ \\
        \hline
        \multirow{2}{*}{$w^p_{\bar m,m}$}
          & $\mathbb Z$          & $\mathbb Z$          & $\mathbb Z$          \\
        \cline{2-4}
          & $\mathbb Z+\tfrac12$ & $\mathbb Z+\tfrac12$ & $\mathbb Z+\tfrac12$ \\
        \hline
        \multirow{2}{*}{$(G^I)^p_{\bar m,m}$}
          & $\mathbb Z$          & $\mathbb Z+\tfrac12$ & $\mathbb Z$          \\
        \cline{2-4}
          & $\mathbb Z+\tfrac12$ & $\mathbb Z$          & $\mathbb Z+\tfrac12$ \\
        \hline
        \multirow{2}{*}{$V^p_{\bar m,m}$}
          & $\mathbb Z$          & $\mathbb Z$          & $\mathbb Z$          \\
        \cline{2-4}
          & $\mathbb Z+\tfrac12$ & $\mathbb Z+\tfrac12$ & $\mathbb Z+\tfrac12$ \\
        \hline
    \end{tabular}
\end{table}
\\
Therefore, we have derived a $\mathcal{N}=2$ supersymmetric $\mathcal{L}_{\Lambda=-1}w_{1+\infty}$ algebra in $\mathcal{N}=2$ SCFT$_3$\footnote{As we detail in appendix \ref{app:Closure}, we assume that these CFTs have a twist gap with the only low twist primaries being the identity, stress tensor, supersymmetry current and the $R-$symmetry current.}. 

\section{Realizing $\mathcal{L}_{\Lambda}\mathfrak{s}w_{1+\infty}$ from the AdS Bulk}\label{sec:bulkanalysis}
Having discussed how the $\mathcal{N}=1,2$ supersymmetric $\mathcal{L}_{\Lambda=-1}w_{1+\infty}$ algebra can be realized in an abstract CFT, we now proceed to a bulk analysis and motivate how it can arise as a cosmological constant deformation of it's flat space counterpart. We follow the strategy of \cite{Taylor:2023ajd}, where the authors consider the expansion of the AdS Virasoro-Shapiro amplitude \cite{Alday:2022uxp,Alday:2022xwz,Alday:2023jdk,Alday:2023mvu}  (which from the CFT perspective is the four point stress tensor correlator) up to first order in $\Lambda$ and extract the corresponding corrections to the algebra of the graviton modes. Essentially, instead of the full AdS boundary correlator, we consider a curvature corrected flat space scattering amplitude. Similarly, we will extract the gravitino four point amplitude corrections and determine the modified algebras. 

\subsection{Curvature corrections to the Virasoro-Shapiro amplitude}
In a series of papers, the curvature corrections to the flat space Virasoro-Shapiro String theory amplitude has been analyzed. In particular, if we consider the graviton four point amplitude, up to first order in $\Lambda$, we find \cite{Taylor:2023ajd}\footnote{The authors of \cite{Taylor:2023ajd} use the connection between the Mellin space amplitude in AdS \cite{Alday:2022uxp,Alday:2022xwz,Alday:2023jdk,Alday:2023mvu} and the flat space S matrix in the $\Lambda\to 0$ limit \cite{Penedones:2010ue}. More precisely, they use the fact that the Mellin space correlator can be expanded in inverse powers of the AdS radius, or equivalently, in powers of the cosmological constant. In the flat limit, the $S,T,U$ Mellin variables reduce to the flat spacetime Mandelstam variables. They keep the first order correction in $\Lambda$ and multiply the scalar Mellin amplitude with the appropriate spinor-helicity structures that correspond to a four-graviton amplitude in four dimensional spacetime.},
\begin{align}
    A_{4}^{(h^- h^- h^+ h^+)}=\kappa^2\frac{\langle 12\rangle^6[4 3]}{\langle 13\rangle\langle 14\rangle\langle 23\rangle\langle 24\rangle\langle 34\rangle}\bigg(-\frac{1}{2}+\Lambda\big(\frac{1}{s}+\frac{1}{t}+\frac{1}{u}\big)\bigg).
\end{align}
Similarly, we can multiply the scalar function by appropriate spinor-helicity brackets (with the overall normalization fixed using supersymmetry \cite{Elvang:2011fx}) to determine the gravitino four point amplitude. 
\begin{align}
    A_4^{(\psi^-\psi^-\psi^+\psi^+)}=-\frac{\kappa^2 \langle 12\rangle^5[43]}{\langle 13\rangle\langle 14\rangle\langle 23\rangle\langle 24\rangle}\bigg(-\frac{1}{2}+\Lambda\big(\frac{1}{s}+\frac{1}{t}+\frac{1}{u}\big)\bigg).
\end{align}
We also find the mixed four point amplitude,
\begin{align}
    A_4^{(h^-\psi^-h^+\psi^+)}=-\frac{\kappa^2 \langle 12\rangle^5[43]}{\langle 13\rangle\langle 23\rangle\langle 24\rangle\langle 34\rangle}\bigg(-\frac{1}{2}+\Lambda\big(\frac{1}{s}+\frac{1}{t}+\frac{1}{u}\big)\bigg).
\end{align}
We are interested in deriving the operator product expansions of the celestial conformal primaries dual to the positive helicity particles. We do this by considering the momenta $p_3,p_4$ to be collinear and then mode expanding in the coordinates of the celestial sphere.
\subsection{The $\Lambda$-corrected celestial OPE}
We are interested in the collinear limit of the momenta of the positive helicity particles. We parametrize the spinor-helicity variables using the energies $\omega_i$ and the coordinates of the celestial sphere $(z_i,\Bar{z}_i)$ such that,
\begin{align}
    \langle ij\rangle=\sqrt{\omega_i\omega_j}z_{ij}, [ij]=\sqrt{\omega_i\omega_j}\Bar{z}_{ji},
\end{align}
where $z_{ij}=z_i-z_j$ and $\Bar{z}_{ij}=\Bar{z}_i-\Bar{z}_j$. The Mandelstam variables are then given by,
\begin{align}
   s=\omega_3\omega_4 z_{34}\Bar{z}_{34},t=\omega_2\omega_3 z_{23}\Bar{z}_{23},u=\omega_2\omega_4 z_{24}\Bar{z}_{24}.
\end{align}
We then take the collinear limit $z_3\to z_4$ while keeping $\Bar{z}_3$ and $\Bar{z}_4$ fixed, which we can do in split signature Klein spacetime $\mathbb{R}^{2,2}$ or if we complexify the momenta. We define $P=p_3+p_4$ as the combined momenta. For the four graviton amplitude, we find,
\begin{align}\label{hhhhcollinear}
    A_4^{(h^-h^-h^+h^+)}(1,2,3,4)&=\Bigg(-\frac{1}{2z_{34}}\frac{\kappa\omega_P^2\Bar{z}_{34}}{\omega_3\omega_4 }+\Lambda\bigg(\frac{1}{z_{34}^2}\frac{\kappa\omega_P^2}{\omega_3^2\omega_4^2}+\frac{1}{z_{34}}\frac{\kappa\omega_P^2(z_{14}+z_{24})}{\omega_3^2\omega_4^2 z_{14}z_{24}}\bigg)\Bigg)\bigg(\frac{\kappa\langle 12\rangle^6}{\langle 1 P\rangle^2\langle 2 P\rangle^2}\bigg)+\cdots\notag\\
    &=\Bigg(-\frac{1}{2 z_{34}}\frac{\kappa\omega_P^2\Bar{z}_{34}}{\omega_3\omega_4 }+\frac{\Lambda\kappa\omega_P^2}{\omega_3^2\omega_4^2}\bigg(\frac{1}{z_{34}^2}+\frac{1}{2z_{34}}\partial_{z_4}\bigg)\Bigg)A_3^{(h^- h^- h^+)}(1,2,P)+\cdots,
\end{align}
where the $+\cdots$ are terms regular in $z_{34}$. The four-gravitino amplitude in the collinear limit is,
\begin{align}\label{psi4pointcollinear}
    A_4^{(\psi^-\psi^-\psi^+\psi^+)}(1,2,3,4)&=-\frac{1}{z_{34}}\frac{\kappa^2\Lambda z_{12}^5}{z_{14}^2 z_{24}^2}\bigg(\frac{\omega_1\omega_2}{\omega_3\omega_4}\bigg)^{\frac{3}{2}}+\cdots=-\frac{\kappa\Lambda\omega_P^2}{z_{34}(\omega_3\omega_4)^{\frac{3}{2}}}\bigg(\kappa \frac{\langle 12\rangle^5}{\langle 1 P\rangle^2\langle 2 P\rangle^2}\bigg)+\cdots\notag\\
    &=-\frac{\kappa\Lambda\omega_P^2}{z_{34}(\omega_3\omega_4)^{\frac{3}{2}}}A_3^{\psi^- \psi^- h^+}(1,2,P)+\cdots.
\end{align}
We note that this amplitude is regular in flat spacetime and acquires a simple pole at first order, when we turn on a non-zero cosmological constant. Finally, the mixed four point amplitude has the following expansion:
\begin{align}\label{mixedfourpointcollinear}
    &A_4^{(h^-\psi^-h^+\psi^+)}=\frac{\kappa^2}{2 z_{34}}\frac{z_{12}^5 \Bar{z}_{34}\omega_1^2\omega_2^{\frac{3}{2}}}{z_{14}z_{24}^2 \omega_3\sqrt{\omega_4}}+\Lambda\kappa^2\bigg(-\frac{1}{z_{34}^2}\frac{z_{12}^5\omega_1^2\omega_2^{\frac{3}{2}}}{z_{14}z_{24}^2\omega_3^2\omega_4^{\frac{3}{2}}}-\frac{1}{z_{34}}\frac{z_{12}^5(z_{14}+z_{24})\omega_1^2\omega_2^{\frac{3}{2}}}{z_{14}^2 z_{24}^3\omega_3^2\omega_4^{\frac{3}{2}}}\bigg)+\cdots\notag\\
    &=\Bigg(\frac{1}{z_{34}}\frac{\kappa\Bar{z}_{34}(\omega_3+\omega_4)^{\frac{3}{2}}}{2\omega_3\sqrt{\omega_4}}+\Lambda\bigg(-\frac{1}{z_{34}^2}\frac{\kappa(\omega_3+\omega_4)^{\frac{3}{2}}}{\omega_3^2\omega_4^{\frac{3}{2}}}-\frac{1}{z_{34}}\frac{\kappa(z_{14}+z_{24})(\omega_3+\omega_4)^{\frac{3}{2}}}{z_{14}z_{24}\omega_3^2\omega_4^{\frac{3}{2}}}\bigg)\Bigg)A_3^{h^-\psi^- \psi^+}(1,2,P).
\end{align}
To extract the OPE between the celestial primary graviton operators, we perform a Mellin transform with respect to the $\omega_i$ which is implemented by the following integrals:
\begin{align}
    \prod_{i=1}^{4}\int_0^{\infty}d\omega_i~\omega_i^{\Delta_i-1}.
\end{align}
The analysis for the positive helicity graviton modes in \eqref{hhhhcollinear} was performed in \cite{Taylor:2023ajd}. Here, we perform this transformation for the gravitino four point amplitude in the collinear limit \eqref{psi4pointcollinear}. Performing a Mellin transform on \eqref{psi4pointcollinear}, we find the following integral\footnote{We suppress the momentum conserving delta function which at leading order is just $\delta^4(p_1+p_2+P)$.}:
\begin{align}
    -\frac{\kappa\Lambda}{z_{34}}\bigg(\prod_{i=1}^{4}\int_0^\infty d\omega_i~\omega_i^{\Delta_i-1}\bigg)\frac{\omega_P^2}{(\omega_3\omega_4)^{\frac{3}{2}}}A_3^{\psi^-\psi^- h^+}(1,2,P).
\end{align}
The Mellin transforms with respect to $\omega_1,\omega_2$ are trivial. For $\omega_3,\omega_4$, it is convinient to perform the following variable change:
\begin{align}
    &\omega_3=x\omega_P\notag\\&\omega_4=(1-x)\omega_P.
\end{align}
This yields the following integral at leading order in $\Bar{z}_{34}$,
\begin{align}
    &-\frac{\kappa\Lambda}{z_{34}}\int_{0}^{1}dx\int_{0}^{\infty}d\omega_P~\omega_P^{\Delta_3+\Delta_4-2}x^{\Delta_3-1-\frac{3}{2
    }}(1-x)^{\Delta_4-1-\frac{3}{2}}(A_3)^{(\psi^-\psi^- h^+)}_{\Delta_1,\Delta_2}(\omega_P,z_4,\Bar{z}_4)\notag\\
    &=\frac{-\kappa\Lambda}{z_{34}}B(\Delta_3-\frac{3}{2},\Delta_4-\frac{3}{2})(A_3)^{(\psi^-\psi^-h^+)}_{\Delta_1,\Delta_2,\Delta_3+\Delta_4-1}.
\end{align}
From this, we can read off the gravitino OPE,
\begin{align}\label{psipsiOPE}
    \psi^+_{\Delta_3}(z_3,\Bar{z}_3)\psi^+_{\Delta_4}(z_4,\Bar{z}_4)=\frac{-\kappa\Lambda}{z_{34}}B(\Delta_3-\frac{3}{2},\Delta_4-\frac{3}{2})h^+_{\Delta_3+\Delta_4-1}(z_4,\Bar{z}_4)+\cdots.
\end{align}
If we include the contributions of the anti-holomorphic descendents, this gets modified to,
\begin{align}\label{psipsiOPE1}
    \psi^+_{\Delta_3}(z_3,\Bar{z}_3)\psi^+_{\Delta_4}(z_4,\Bar{z}_4)=\frac{-\kappa\Lambda}{z_{34}}\sum_{n=0}^{\infty}\frac{\Bar{z}_{34}^n}{n!}B(\Delta_3-\frac{3}{2}+n,\Delta_4-\frac{3}{2})\partial_{\Bar{z_4}}^{n} h^+_{\Delta_3+\Delta_4-1}(z_4,\Bar{z}_4)+\cdots.
\end{align}
We will now use this OPE to extract the conformally soft operators, mode expand and extract the algebra. 
\subsection{Mode expansions and the $\mathcal{L}_{\Lambda}w_{1+\infty}$ algebra}
We begin by defining the conformally soft gravitinos and gravitons.
\begin{align}
    S^k(z,\Bar{z})=\lim_{\epsilon\to 0}\epsilon\psi^+_{\frac{3}{2}-k+\epsilon}(z,\Bar{z}),~H^k(z,\Bar{z})=\lim_{\epsilon\to 0}\epsilon h^{+}_{2-k+\epsilon},~k\in\mathbb{Z}_{\ge 0}.
\end{align}
This yields,
\begin{align}\label{softOPE1}
    S^{k_1}(z_1,\Bar{z}_1)S^{k_2}(z_2,\Bar{z}_2)&=-\frac{\kappa\Lambda}{z_{12}}\lim_{\epsilon_1\to 0}\lim_{\epsilon_2\to 0}\epsilon_1\epsilon_2\sum_{n=0}^{\infty}\frac{\Bar{z}_{12}^{n}}{n!}B(n-k_1+\epsilon_1,-k_2+\epsilon_2)\partial_{\Bar{z}_2}^n h^+_{2-(k_1+k_2)+(\epsilon_1+\epsilon_2)}(z_2,\Bar{z}_2)+\cdots\notag\\
    &=-\frac{\kappa\Lambda}{z_{12}}\lim_{\epsilon_1\to 0}\lim_{\epsilon_2\to 0}\frac{\epsilon_1\epsilon_2}{\epsilon_1+\epsilon_2}\sum_{n=0}^{\infty}\frac{\Bar{z}_{12}^{n}}{n!}B(n-k_1+\epsilon_1,-k_2+\epsilon_2)\partial_{\Bar{z}_2}^n H^{k_1+k_2}(z_2,\Bar{z}_2)+\cdots.
\end{align}
The only terms from the sum that contribute in the limit $\epsilon_1\to 0,\epsilon_2\to 0$ limits are those for which the beta function is singular. For $n-k_1\in\mathbb{Z}_{\le 0}$, we have,
\begin{align}\label{betafunctionid1}
    B(n-k_1+\epsilon_1,-k_2+\epsilon_2)=\frac{\Gamma(n-k_1+\epsilon_1)\Gamma(-k_2+\epsilon_2)}{\Gamma(n-(k_1+k_2)+(\epsilon_1+\epsilon_2))}=\frac{(\epsilon_1+\epsilon_2)}{\epsilon_1\epsilon_2}\frac{\Gamma(k_1+k_2-n+1)}{\Gamma(k_1-n+1)\Gamma(k_2+1)}+\cdots,
\end{align}
where the $\cdots$ includes terms that do not contribute to the soft OPE. Note that the sum over $n$ in \eqref{softOPE1} now has an upper limit, which is $k_1$. To derive the above formula we used,
\begin{align}
    \Gamma(-n+\epsilon)=\frac{(-1)^n}{\Gamma(n+1)}\bigg(\frac{1}{\epsilon}+H_n-\gamma_E\bigg)+\order{\epsilon}, n\in\mathbb{Z}_{\ge 0},
\end{align}
where $H_n$ is the nth Harmonic number and $\gamma_E$ is the Euler-Mascheroni constant. We also note that,
\begin{align}
    \frac{\Gamma(k_1+k_2-n+1)}{\Gamma(k_1-n+1)\Gamma(k_2+1)}=\binom{k_1+k_2-n}{k_2}.
\end{align}
Substituting \eqref{betafunctionid1} in \eqref{softOPE1} and taking the $\epsilon_1\to 0,\epsilon_2\to 0$ limits results in,
\begin{align}\label{softOPE2}
    S^{k_1}(z_1,\Bar{z}_1)S^{k_2}(z_2,\Bar{z}_2)=-\frac{\kappa\Lambda}{z_{12}}\sum_{n=0}^{k_1}\frac{\Bar{z}_{12}^n}{n!}\binom{k_1+k_2-n}{k_2}\partial_{\Bar{z}_2}^{n}H^{k_1+k_2}(z_2,\Bar{z}_2)+\cdots .
\end{align}
The important point to note is that sum over the anti-holomorphic descendants has truncated in the soft limit. We now mode expand the soft operators in the anti-holomorphic coordinates. First, we note that $S^k(z,\Bar{z})$ has $(h,\Bar{h})=(\frac{\Delta+J}{2},\frac{\Delta-J}{2})=(\frac{3}{2}-\frac{k}{2},-\frac{k}{2})$ whereas $H^k(z,\Bar{z})$ has $(h,\Bar{h})=(2-\frac{k}{2},-\frac{k}{2})$. Thus, we expand,
\begin{align}\label{Skzbarmodeexpansion}
    &S^k(z,\Bar{z})=\sum_{\Bar{m}=-\frac{k}{2}}^{\frac{k}{2}}\frac{S^k_{\Bar{m}}(z)}{\Bar{z}^{\Bar{m}-\frac{k}{2}}}, H^k(z,\Bar{z})=\sum_{\Bar{m}=-\frac{k}{2}}^{\frac{k}{2}}\frac{H^k_{\Bar{m}}(z)}{\Bar{z}^{\Bar{m}-\frac{k}{2}}}.
\end{align}
We find, substituting these expansions in \eqref{softOPE2},
\begin{align}\label{softOPE3}
    \sum_{\Bar{m}=-\frac{k_1}{2}}^{\frac{k_1}{2}}\sum_{\Bar{n}=-\frac{k_2}{2}}^{\frac{k_2}{2}}\Bar{z}_1^{\frac{k_1}{2}-\Bar{m}}\Bar{z}_2^{\frac{k_2}{2}-\Bar{n}}S^{k_1}_{\Bar{m}}(z_1)S^{k_2}_{\Bar{n}}(z_2)
    =-\frac{\kappa\Lambda}{z_{12}}\sum_{n=0}^{k_1}\frac{\Bar{z}_{12}^n}{n!}\binom{k_1+k_2-n}{k_2}\partial^n_{\Bar{z}_2}\sum_{\Bar{l}=-\frac{k_1+k_2}{2}}^{\frac{k_1+k_2}{2}}\Bar{z}_2^{\frac{k_1+k_2}{2}-\Bar{l}}H^{k_1+k_2}_{\Bar{l}}(z_2)+\cdots.
\end{align}
We use the formulae,
\begin{align}
    \Bar{z}_{12}^n=\sum_{j=0}^{n}(-1)^j\binom{n}{j}\Bar{z}_1^{n-j}\Bar{z}_2^j,
\end{align}
and,
\begin{align}
    \partial_{\Bar{z}_2}^{n}\sum_{\Bar{l}=-\frac{k_1+k_2}{2}}^{\frac{k_1+k_2}{2}}\Bar{z}_2^{\frac{k_1+k_2}{2}-\Bar{l}}=\sum_{\Bar{l}=-\frac{k_1+k_2}{2}}^{\frac{k_1+k_2}{2}}\frac{\Gamma(1-\Bar{l}+\frac{k_1+k_2}{2})}{\Gamma(1-\Bar{l}-n+\frac{k_1+k_2}{2})}\Bar{z}_2^{\frac{k_1+k_2}{2}-\Bar{l}-n},
\end{align}
which requires $\frac{k_1+k_2}{2}-\Bar{l}\ge n$. Using these formulae in \eqref{softOPE3} results in,
\begin{align}\label{softOPE4}
    &\sum_{\Bar{m}=-\frac{k_1}{2}}^{\frac{k_1}{2}}\sum_{\Bar{n}=-\frac{k_2}{2}}^{\frac{k_2}{2}}\Bar{z}_1^{\frac{k_1}{2}-\Bar{m}}\Bar{z}_2^{\frac{k_2}{2}-\Bar{n}}S^{k_1}_{\Bar{m}}(z_1)S^{k_2}_{\Bar{n}}(z_2)
   \notag\\&=-\frac{\kappa\Lambda}{z_{12}}\sum_{n=0}^{k_1}\sum_{j=0}^{n}\sum_{\Bar{l}=-\frac{k_1+k_2}{2}}^{\frac{k_1+k_2}{2}}(-1)^j\binom{n}{j}\frac{1}{n!}\binom{k_1+k_2-n}{k_2}\frac{\Gamma(1-\Bar{l}+\frac{k_1+k_2}{2})}{\Gamma(1-\Bar{l}-n+\frac{k_1+k_2}{2})}\Bar{z}_1^{n-j}\Bar{z}_2^{\frac{k_1+k_2}{2}-\Bar{l}-n+j}H^{k_1+k_2}_{\Bar{l}}(z_2)+\cdots .
\end{align}
Let us focus on a particular term in these sums. Set,
\begin{align}
    a=\frac{k_1}{2}-\Bar{m},b=\frac{k_2}{2}-\Bar{n},
\end{align}
and focus on $\Bar{z}_1^a\Bar{z}_2^b$. On the RHS of \eqref{softOPE4}, this requires,
\begin{align}
    &n-j=a,\frac{k_1+k_2}{2}-\Bar{l}-n+j=b\implies j=n-a, \Bar{l}=\Bar{m}+\Bar{n}.
\end{align}
The sum over $n$ is also restricted as a consequence of $n\le \frac{k_1+k_2}{2}-\Bar{l}$ to obtain a non-zero contribution. Therefore,
\begin{align}
    S^{k_1}_{\Bar{m}}(z_1)S^{k_2}_{\Bar{n}}(z_2)=-\frac{\kappa\Lambda}{z_{12}}\sum_{n=0}^{\min{(k_1,a+b})}(-1)^{n-a}\binom{n}{n-a}\frac{1}{n!}\binom{k_1+k_2-n}{k_2}\frac{\Gamma(1+a+b)}{\Gamma(1+a+b-n)}H_{\Bar{m}+\Bar{n}}^{k_1+k_2}(z_2)+\cdots.
\end{align}
We now use the following binomial identity,
\begin{align}
    \frac{1}{n!}\binom{n}{n-a}\frac{\Gamma(1+a+b)}{\Gamma(1+a+b-n)}=\binom{a+b}{a}\binom{b}{n-a},
\end{align}
and the following sum,
\begin{align}
    \sum_{n=a}^{\min{(k_1,a+b)}}(-1)^{n-a}\binom{b}{n-a}\binom{k_1+k_2-n}{k_1-n}=\binom{k_1+k_2-a-b}{k_2-b}.
\end{align}
Therefore,
\begin{align}\label{softOPE5}
    S^{k_1}_{\Bar{m}}(z_1)S^{k_2}_{\Bar{n}}(z_2)=-\frac{\kappa\Lambda}{z_{12}}\binom{a+b}{a}\binom{k_1+k_2-a-b}{k_2-b}H^{k_1+k_2}_{\Bar{m}+\Bar{n}}(z_2).
\end{align}
Finally, we mode expand in the holomorphic coordinates,
\begin{align}\label{Szmodeexpansion}
    S_{\Bar{m}}^k(z)=\sum_{m=-\infty}^{\infty}\frac{S_{\Bar{m},m}^{k}}{z^{m+\frac{3}{2}-\frac{k}{2}}},H_{\Bar{m}}^k(z)=\sum_{m=-\infty}^{\infty}\frac{H_{\Bar{m},m}^{k}}{z^{m+2-\frac{k}{2}}}.
\end{align}
To obtain the modes, we use Cauchy's integral formula.
\begin{align}
    S^k_{\Bar{m},m}=\oint\frac{dz}{2\pi i}z^{m-\frac{k}{2}+\frac{1}{2}}S_{\Bar{m}}^{k}(z),~H^k_{\Bar{m},m}=\oint\frac{dz}{2\pi i}z^{m-\frac{k}{2}+1}H_{\Bar{m}}^{k}(z),
\end{align}
where the contours enclose the origin. In \eqref{softOPE5}, there is an implicit radial ordering. Restoring it, we write,
\begin{align}\label{softOPE6}
    \mathcal{R}(S_{\Bar{m}}^{k_1}(z_1)S_{\Bar{n}}^{k_2}(z_2))=\Bigg\{\begin{split}
        S_{\Bar{m}}^{k_1}(z_1)S_{\Bar{n}}^{k_2}(z_2), |z_1|>|z_2|\\
        -S_{\Bar{n}}^{k_2}(z_2)S_{\Bar{m}}^{k_1}(z_1), |z_2|>|z_1|
    \end{split}
    \Bigg\}=-\frac{\kappa\Lambda}{z_{12}}\binom{a+b}{a}\binom{k_1+k_2-a-b}{k_2-b}H^{k_1+k_2}_{\Bar{m}+\Bar{n}}(z_2).
\end{align}
Let us perform a contour integral with respect to $z_1,z_2$. We fix the contour for $z_2$ to be a circle of a fixed radius $r$ enclosing the origin. For the radial ordering $|z_1|>|z_2|$ we choose the contour for the $z_1$ integral to be a circle of radius $r_+$ enclosing the origin. Similarly, for $|z_1|<|z_2|$, we choose a circle of radius $r_-$ also enclosing the origin. Therefore,
\begin{align}
    &S_{\Bar{m},m}^{k_1}S_{\Bar{n},n}^{k_2}=\oint_{|z_2|=r}\frac{dz_2}{2\pi i}z_2^{n-\frac{k_2}{2}+\frac{1}{2}}\oint_{|z_1|=r_+}\frac{dz_1}{2\pi i}z_1^{m-\frac{k_1}{2}+\frac{1}{2}}\mathcal{R}(S_{\Bar{m}}^{k_1}(z_1)S_{\Bar{n}}^{k_2}(z_2)),|z_1|>|z_2|\notag\\
    &S_{\Bar{n},n}^{k_2}S_{\Bar{m},m}^{k_1}=-\oint_{|z_2|=r}\frac{dz_2}{2\pi i}z_2^{n-\frac{k_2}{2}+\frac{1}{2}}\oint_{|z_1|=r_-}\frac{dz_1}{2\pi i}z_1^{m-\frac{k_1}{2}+\frac{1}{2}}\mathcal{R}(S_{\Bar{m}}^{k_1}(z_1)S_{\Bar{n}}^{k_2}(z_2)),~|z_1|<|z_2|.
\end{align}
Thus,
\begin{align}
    \{S_{\Bar{m},m}^{k_1},S_{\Bar{n},n}^{k_2}\}=\oint_{|z_2|=r}\frac{dz_2}{2\pi i}z_2^{n-\frac{k_2}{2}+\frac{1}{2}}\bigg(\oint_{|z_1|=r_+}\frac{dz_1}{2\pi i}-\oint_{|z_1|=r_-}\frac{dz_1}{2\pi i}\bigg)z_1^{m-\frac{k_1}{2}+\frac{1}{2}}\mathcal{R}(S_{\Bar{m}}^{k_1}(z_1)S_{\Bar{n}}^{k_2}(z_2)),
\end{align}
The difference between the $z_1$ contours can be deformed such that it becomes a contour integral around $z_2$ resulting in,
\begin{align}
     \{S_{\Bar{m},m}^{k_1},S_{\Bar{n},n}^{k_2}\}=\oint_{|z_2|=r}\frac{dz_2}{2\pi i}z_2^{n-\frac{k_2}{2}+\frac{1}{2}}\oint_{|z_1-z_2|=0}\frac{dz_1}{2\pi i}z_1^{m-\frac{k_1}{2}+\frac{1}{2}}\mathcal{R}(S_{\Bar{m}}^{k_1}(z_1)S_{\Bar{n}}^{k_2}(z_2)).
\end{align}
Using the OPE \eqref{softOPE6}, we find,
\begin{align}\label{softOPE7}
    &\{S_{\Bar{m},m}^{k_1},S_{\Bar{n},n}^{k_2}\}\notag\\&=-\kappa\Lambda\binom{\frac{k_1+k_2}{2}-\Bar{m}-\Bar{n}}{\frac{k_1}{2}-\Bar{m}}\binom{\frac{k_1+k_2}{2}+\Bar{m}+\Bar{n}}{\frac{k_2}{2}+\Bar{n}}\oint_{|z_2|=r}\frac{dz_2}{2\pi i}z_2^{n-\frac{k_2}{2}+\frac{1}{2}}\oint_{|z_1-z_2|=0}\frac{dz_1}{2\pi i}z_1^{m-\frac{k_1}{2}+\frac{1}{2}}\frac{H_{\Bar{m}+\Bar{n}}^{k_1+k_2}(z_2)}{z_1-z_2}\notag\\
    &=-\kappa\Lambda\binom{\frac{k_1+k_2}{2}-\Bar{m}-\Bar{n}}{\frac{k_1}{2}-\Bar{m}}\binom{\frac{k_1+k_2}{2}+\Bar{m}+\Bar{n}}{\frac{k_2}{2}+\Bar{n}}\oint_{|z_2|=r}\frac{dz_2}{2\pi i}z_2^{n+m-\frac{k_1+k_2}{2}+1}H_{\Bar{m}+\Bar{n}}^{k_1+k_2}(z_2)\notag\\
    &=-\kappa\Lambda\binom{\frac{k_1+k_2}{2}-\Bar{m}-\Bar{n}}{\frac{k_1}{2}-\Bar{m}}\binom{\frac{k_1+k_2}{2}+\Bar{m}+\Bar{n}}{\frac{k_2}{2}+\Bar{n}}H^{k_1+k_2}_{\Bar{m}+\Bar{n},m+n}.
\end{align}
Let us now define the functions,
\begin{align}
    F_k(\Bar{m})=\Gamma(\frac{k}{2}-\Bar{m}+1)\Gamma(\frac{k}{2}+\Bar{m}+1).
\end{align}
We then find,
\begin{align}
    \binom{\frac{k_1+k_2}{2}-\Bar{m}-\Bar{n}}{\frac{k_1}{2}-\Bar{m}}\binom{\frac{k_1+k_2}{2}+\Bar{m}+\Bar{n}}{\frac{k_2}{2}+\Bar{n}}=\frac{F_{k_1+k_2}(\Bar{m}+\Bar{n})}{F_{k_1}(\Bar{m})F_{k_2}(\Bar{n})}.
\end{align}
Let us redefine\footnote{For $\Lambda=-1$, we choose $\Lambda^{\frac{1}{4}}=e^{\frac{i\pi}{4}}$.},
\begin{align}\label{GintermsofS}
    G^{1+\frac{k}{2}}_{\Bar{m},m}=\frac{i\sqrt{2}F_k(\Bar{m})}{\kappa\Lambda^{\frac{1}{4}}}S^{k}_{\Bar{m},m},~w^{1+\frac{k}{2}}_{\Bar{m},m}=\frac{F_k(\Bar{m})}{\kappa}H^{k}_{\Bar{m},m}.
\end{align}
Then, using \eqref{softOPE7}, we obtain
\begin{align}
    \{G^{p}_{\Bar{m},m},G^{q}_{\Bar{n},n}\}=2\sqrt{\Lambda}w^{p+q-1}_{\Bar{m}+\Bar{n},m+n},
\end{align}
which is exactly the defining anti-commutation relation of the $\mathcal{N}=1$ $\mathcal{L}_{\Lambda}w_{1+\infty}$ algebra, now realized by the conformally soft gravitino and graviton modes. Finally, along with the bosonic algebra of the conformally soft gravitons derived in \cite{Taylor:2023ajd}\footnote{It is important to note at this point that in \cite{Taylor:2023ajd}, the authors modify the OPE of the soft gravitons to ensure consistency with the Jacobi identity. It is with this modification that the $\Lambda$ deformed $[w,w]$ algebra follows.} which is the first line of \eqref{LLambdaw1infinity}, we can use the Jacobi identity to derive the commutator of $G$ with $w$ as we show in appendix \ref{app:Jacobi}. We note from \eqref{Skzbarmodeexpansion} and \eqref{GintermsofS} that the celestial soft graviton and gravitino modes have $1-p\le \Bar{m}\le p-1$. From \eqref{Szmodeexpansion}, we can also restrict to $m-p\ge -2$ for the gravitons and $m-p\ge -\frac{3}{2}$ for the gravitinos if we demand regularity at $z=0$. In the CFT construction of section \ref{sec:LLambdawinfNeq1}, we found modes that satisfy $\Bar{m}+p\ge 1$, along with $m-p\ge -2$ for the gravitons and $m-p\ge -\frac{3}{2}$ for the gravitinos. In the perturbative bulk computation of this section, we have found an upper bound $\Bar{m}=p-1$ which also happens to be the value at which the coefficient of the anti-holomorphic weight-raising operator becomes zero, see \eqref{LandLbaronG}. In the CFT construction, \cite{Strominger:2026yrh} used the other conformal generators to obtain modes that have $\Bar{m}> p-1$, with our supersymmetric construction also allowing us to continue beyond this limit. It is also easy to generalize this analysis to the $\mathcal{N}=2$ case so we do not present the details here.

\section{An Infinite set of Positivity Conditions}\label{app:Positivity}
We study an application of the supersymmetric $\mathcal{L}_{\Lambda=-1}w_{1+\infty}$ algebra in this section. We show that the fermionic $\{G,G\}$ anti-commutator gives rise to an infinite set of positivity conditions, one of which implies the ANEC. Before we proceed, we must derive the reality properties of $w$ and $G$. We focus on $\mathcal{N}=1$ theories but the following analysis can be generalized to $\mathcal{N}=2$ supersymmetry.
\subsection{Reality conditions}
The lowest weight states of the $\mathcal{N}=1$ $\mathcal{L}_{\Lambda=-1}w_{1+\infty}$ are the modes of the ANEC operator and light-ray supersymmetry operator. The former is given by \eqref{CordovaShao}. In terms of the ANEC operator $\mathcal{E}(\phi)$ we have,
\begin{align}
    M_k=\int_0^{2\pi}d\phi~e^{ik\phi}\mathcal{E}(\phi).
\end{align}
since $\mathcal{E}(\phi)$ is Hermitian, we find that,
\begin{align}
    M_k^\dagger=M_{-k}.
\end{align}
Therefore,
\begin{align}
 &M_{2p-3}^{\dagger}=-(-i)^{2p+1}(w^p_{1-p,-2+p})^{\dagger}=M_{-2p+3}=-i^{3-2p}w^{3-p}_{-2+p,1-p}\notag\\
&\implies (w^p_{1-p,-2+p})^{\dagger}=w^{3-p}_{-2+p,1-p}.
\end{align}
We can raise the weights $1-p,-2+p$ using $\Bar{L}_{1;0}$ and $L_{1;0}$. Using the fact that these quantities are Hermitian (anti-)conjugates, we then find in general,
\begin{align}\label{wreality}
    (w^p_{\Bar{m},m})^{\dagger}=w^{3-p}_{m,\Bar{m}}.
\end{align}
Thus, $p\to 3-p$ along with an exchange of the holomorphic and anti-holomorphic dimensions is equivalent to Hermitian conjugation of the $w$ generators.

Next, we consider the modes of the supersymmetric light-ray operator \eqref{susylightrayNeq1modes}. We have,
\begin{align}
    F_r^\dagger=F_{-r}.
\end{align}
Thus,
\begin{align}
    &F_{2q-\frac{5}{2}}^{\dagger}=(i^{2q}G^q_{1-q,q-\frac{3}{2}})^{\dagger}=F_{-2q+\frac{5}{2}}=i^{1-2q}G^{\frac{5}{2}-q}_{q-\frac{3}{2},1-q}\notag\\
    &\implies (G^q_{1-q,q-\frac{3}{2}})^{\dagger}=i G^{\frac{5}{2}-q}_{q-\frac{3}{2},1-q}.
\end{align}
One then finds in general,
\begin{align}\label{Greality}
    (G^p_{\Bar{m},m})^\dagger=i G^{\frac{5}{2}-p}_{m,\Bar{m}}.
\end{align}
Thus, $p\to \frac{5}{2}-p$ along with exchanging the holomorphic and anti-holomorphic dimensions is equivalent to Hermitian conjugation for the $G$ generators. It is also easy to see that these reality conditions are consistent with the defining relations of the algebra \eqref{LLambdaw1infinityLambda-1} and thus it is closed under Hermitian conjugation. This also provides an a posteriori validation of the Hermitian conjugation operations \eqref{wreality}, \eqref{Greality}.
\subsection{Deriving the positivity conditions}
We are now in a position to derive the positivity conditions. Consider the following fermionic operator which is a linear combination of the $G$ modes.
\begin{align}
    A=\sum_{p}c_p G^p_{\Bar{m},m},
\end{align}
where the sum is restricted to the supersymmetric wedge $p+\Bar{m}\ge 1,m-p\ge -\frac{3}{2}$ and we choose $m=f(p),\Bar{m}=\Bar{f}(p)$. Thus, the following is a positive semi-definite operator:
\begin{align}
    &\{A,A^\dagger\}=\sum_{p}\sum_{q}c_p(c_q)^*\{G^p_{\Bar{m},m},(G^q_{\Bar{n},n})^{\dagger}\}\notag\\
    &=i\sum_{p}\sum_{q}c_p(c_q)^*\{G^p_{\Bar{m},m},G^{\frac{5}{2}-q}_{n,\Bar{n}}\}=-2\sum_{p}\sum_{q}c_p c_q^* w^{p-q+\frac{3}{2}}_{\Bar{m}+n,m+\Bar{n}}.
\end{align}
Therefore,
\begin{align}\label{wpositivity}
    \sum_{p}\sum_{q}c_p(c_q)^*\{G^p_{\Bar{m},m},(G^q_{\Bar{n},n})^{\dagger}\}=-2\sum_{p}\sum_{q}c_p c_q^* w^{p-q+\frac{3}{2}}_{\Bar{m}+n,m+\Bar{n}}\ge 0.
\end{align}
Again, we emphasize that $m=f(p),\Bar{m}=\Bar{f}(p)$ and similarly, $n=f(q),\Bar{n}=\Bar{f}(q)$.

Let us first show how the ANEC follows from this inequality. Choose $\Bar{m}=1-p,m=p-\frac{3}{2}$ and similarly $\Bar{n}=1-q,n=q-\frac{3}{2}$. This yields,
\begin{align}
    -2\sum_{p}\sum_{q}c_p c_q^* w^{p-q+\frac{3}{2}}_{-\frac{1}{2}-p+q,-\frac{1}{2}+p-q}=2\sum_p\sum_q i^{-2(p-q)}c_p c_q^* M_{2(p-q)}\ge 0.
\end{align}
To convert this to a statement about $\mathcal{E}(\phi)$ we use the definition,
\begin{align}
    M_{2(p-q)}=\int_{0}^{2\pi}d\phi~e^{2i(p-q)\phi}\mathcal{E}(\phi).
\end{align}
We define the Fourier series,
\begin{align}
    f(\phi)=\sum_p i^{-2p}c_p e^{2i p\phi}.
\end{align}
Then,
\begin{align}
    &0\le \sum_p\sum_q i^{-2(p-q)}c_p c_q^* M_{2(p-q)}= \sum_p\sum_q i^{-2(p-q)}c_p c_q^*\int_0^{2\pi}d\phi~e^{2i(p-q)\phi}\mathcal{E}(\phi).
\end{align}
Commuting the sums past the integral and taking the expectation value in a state $|\Psi\rangle$, we find,
\begin{align}
    \int_0^{2\pi}d\phi|f(\phi)|^2\langle \Psi|\mathcal{E}(\phi)|\Psi\rangle\ge 0,
\end{align}
which is the statement of the averaged null energy condition. Having recovered the ANEC from the lowest weight fermionic modes, let us now see what positivity conditions \eqref{wpositivity} further implies. Let us take $\Bar{m}=1-p+\Bar{k}$ and $m=p-\frac{3}{2}+k$ and similarly, we have $\Bar{n}=1-q+\Bar{k}, n=q-\frac{3}{2}+k$. \eqref{wpositivity} then yields,
\begin{align}\label{genpositivity}
    &-2\sum_p \sum_q c_p c_{q}^{*}w^{\frac{3+2(p-q)}{2}}_{-\frac{1}{2}+k+\Bar{k}-(p-q),-\frac{1}{2}+k+\Bar{k}+p-q}\ge 0\notag\\
    &\implies -2\sum_p \sum_q c_p c_q^* i^{-2(p-q)} \hat{H}_{k+\Bar{k}-\frac{1}{2},k+\Bar{k}-\frac{1}{2};2(p-q)}\ge 0\notag\\
    &\implies -2\sum_p \sum_q c_p c_q^* i^{-2(p-q)}\hat{H}_{r,r;2(p-q)}\ge 0.
\end{align}
where we defined $r=k+\Bar{k}-\frac{1}{2}$ and extended the definition of $H_{\Bar{r},r;k}$ in \eqref{Neq1SCFTgeneraatorsHLLbar} which has $r,\Bar{r}\in\{\frac{1}{2},-\frac{1}{2}\}$, to general half-integer values. It would be interesting to understand the implications of \eqref{genpositivity}, which we leave for a future work.

\acknowledgments
I would like to thank Abhijit Gadde, Shiraz Minwalla, Sridip Pal, Onkar Parrikar and Harshit Rajgadia for discussions and their insightful comments. I also thank Nemani V. Suryanarayana and the IMSc string theory group to whom part of this work was presented. I thank OpenAI's ChatGPT for assistance with algebraic checks, LaTeX code for the figures, and literature searches. Every part of this manuscript is written by me and I take full responsibility
for the scientific content of this paper. This work was supported by the Department of Atomic Energy, Government of India, under Project Identification Number RTI-4012 and the Infosys Endowment for the study of the Quantum Structure of Spacetime.

\appendix
\section{Minkowski Spacetime}\label{app:Minkowski}
In this appendix, we present our notation and conventions for the Minkowski spacetime metric, gamma matrices and the definitions for our light-ray operators of interest.
\subsection{Metric and spinor conventions}
The three dimensional Minkowski spacetime metric in light-cone coordinates is,
\begin{align}
    ds^2=-dy^+ dy^-+dy^2.
\end{align}
The non-zero metric and inverse metric components are,
\begin{align}
    \eta_{-+}=\eta_{+-}=-\frac{1}{2},\eta^{+-}=\eta^{-+}=-2, \eta_{yy}=\eta^{yy}=1.
\end{align}
We choose the following basis of gamma matrices:
\begin{align}
    &(\gamma^+)_a^b=\begin{pmatrix}
        0&0\\
        2&0
    \end{pmatrix},(\gamma^-)_a^b=\begin{pmatrix}
        0&-2\\
        0&0
    \end{pmatrix},(\gamma^y)_a^b=\begin{pmatrix}
        1&0\\
        0&-1
    \end{pmatrix}.
\end{align}
They satisfy,
\begin{align}
    \{\gamma^\mu,\gamma^\nu\}=2\eta^{\mu\nu}.
\end{align}
Let $\lambda_a$ be a spinor. 
We denote it's indices as,
\begin{align}
    \lambda_1=\lambda_{\downarrow},\lambda_2=\lambda_{\uparrow}.
\end{align}
Indices are raised and lowered using the Levi-Civita symbol,
\begin{align}
    \epsilon_{ab}=\epsilon^{ab}=\begin{pmatrix}
        0&1\\
        -1&0
    \end{pmatrix}.
\end{align}
\begin{align}
    \lambda^a=\epsilon^{ab}\lambda_b,\lambda_a=\epsilon_{ba}\lambda^b.
\end{align}
Given a spacetime vector $P_\mu$, we can trade it for a symmetric bi-spinor using the gamma matrices.
\begin{align}
    P_{ab}=(\sigma^\mu)_{ab}P_{\mu}=\begin{pmatrix}
        P_{\downarrow\downarrow}&P_{\downarrow\uparrow}\\
        P_{\uparrow\downarrow}&P_{\uparrow\uparrow}
    \end{pmatrix}=\begin{pmatrix}
        2P_-&P_y\\
        P_y&2P_+
    \end{pmatrix}.
\end{align}
Thus we see that the $\downarrow$ and $\uparrow$ spinor indices are ``square roots" of the $-$ and $+$ light-cone vector indices.
\subsection{The light-ray operators}
We define light-ray operators on the null hypersurface $y^-=0$. These are constructed out of the stress tensor $T_{\mu\nu}$, the supersymmetry current $\mathcal{J}_{\mu a}$ and the $R-$symmetry current $J_{\mu}$. The Cordova-Shao operators are,
\begin{align}
    &\mathcal{E}(y)=\int_{-\infty}^{\infty}dy^+ T_{++}(y^-=0,y^+,y),\notag\\
    &\mathcal{K}(y)=\int_{-\infty}^{\infty}dy^+~y^+ T_{++}(y^-=0,y^+,y),\notag\\
    &\mathcal{N}(y)=\int_{-\infty}^{\infty}dy^+ T_{+y}(y^-=0,y^+,y)
\end{align}
The light-ray supersymmetry operator is,
\begin{align}
    q^I(y)=\int_{-\infty}^{\infty}dy^+ \mathcal{J}^I_{+\uparrow}(y^-=0,y^+,y),
\end{align}
where $I=1,2$ is a fundamental index of $SO(2)$ for $\mathcal{N}=2$ supersymmetry. For $\mathcal{N}=1$, we simply omit the index. Finally, the $R-$symmetry light-ray operator in $\mathcal{N}=2$ theories is,
\begin{align}
    r(y)=\int_{-\infty}^{\infty}dy^+ J^{(R)}_{+}(y^-=0,y^+,y).
\end{align}
The algebra of these five light ray-operators was derived in \cite{S:2026dsj} and was shown to be a supersymmetric $\mathfrak{bms}_3$ algebra. These quantities are local versions of the global super-Poincare generators. They satisfy,
\begin{align}
    &P_+=\int_{-\infty}^{\infty}dy~ \mathcal{E}(y),\notag\\
    &J_{01}=\int_{-\infty}^{\infty}dy~\mathcal{K}(y),\notag\\
    &P_y=\int_{-\infty}^{\infty}dy~\mathcal{N}(y),\notag\\
    &Q^I_{\uparrow}=\int_{-\infty}^{\infty}dy~q^I(y),\notag\\
    &R=\int_{-\infty}^{\infty}dy~r(y).
\end{align}

\section{The Einstein Cylinder}\label{app:EinsteinCylinder}
The conformal map from Minkowski spacetime to the cylinder is given in \cite{Strominger:2026yrh}.
\begin{align}\label{R21tocyl}
    &y^+=-2\Omega\cos(\tau^+)\cos(\tau^-),\notag\\
    &y^-=2\Omega \sin(\tau^+)\sin(\tau^-),\notag\\
    &y=\Omega\sin(\tau^+-\tau^-)\sin(\phi),\notag\\
    &\Omega=\frac{1}{\sin(\tau^+ +\tau^-)+\sin(\tau^+ -\tau^-)\cos(\phi)}.
\end{align}
The metric becomes,
\begin{align}\label{ds2Omega2}
    ds^2=-dy^+ dy^-+dy^2=\Omega^2\big(-4 d\tau^+d\tau^-+\sin^2(\tau^+-\tau^-)d\phi^2\big)=\Omega^2(-d\tau^2+d\theta^2+\sin^2(\theta)d\phi^2),
\end{align}
where $\tau^{\pm}=\frac{\tau\pm \theta}{2}$. The coordinates $(\theta,\phi)$ span a chart of $S^2$ and $\tau$ is a non-compact temporal direction (as usual we take the universal cover of the spacetime obtained by the map \eqref{R21tocyl} to ensure this). Thus, the resulting topology of the metric is $\mathbb{R}\times S^2$ which is the Einstein cylinder. Finally, we perform a Weyl rescaling $g_{\mu\nu}\to \Omega^{-2}g_{\mu\nu}$ to obtain the actual cylinder metric,
\begin{align}
    d\tilde{s}^2=-d\tau^2+d\theta^2+\sin^2(\theta)d\phi^2.
\end{align}
\subsection{The coframe transformation}
Since we are dealing with vector-spinors (the supersymmetry current), we need to specify a local Lorentz frame to define it on the cylinder. We define the following coframes on the plane and the cylinder respectively,
\begin{align}
    &E^0=dt=\frac{dy^+ +dy^-}{2},E^1=dx=\frac{dy^+ -dy^-}{2}, E^2=dy,\notag\\
    &(E')^0=d\tau=d\tau^+ +d\tau^-, (E')^1=d\theta=d\tau^+ -d\tau^-, (E')^2=\sin(\theta)d\phi.
\end{align}
The Minkowski spacetime and Einstein cylinder metrics are then respectively given by,
\begin{align}
    &ds^2_{\text{Mink}}=-(E^0)^2+(E^1)^2+(E^2)^2,\notag\\
&ds^2_{\text{Cyl}}=-(E'^0)^2+(E'^1)^2+(E'^2)^2.
\end{align}
Let us now pullback the flat coframe through the map \eqref{R21tocyl}. For the differentials, we find,
\small
\begin{align}
    &dy^+=\Omega^2\bigg(4\cos^2(\tau^-)\cos^2\big(\frac{\phi}{2}\big)d\tau^+ +4\cos^2(\tau^+)\sin^2\big(\frac{\phi}{2}\big)d\tau^-+2 \cos(\tau^-)\cos(\tau^+)\sin(\tau^--\tau^+)\sin(\phi)d\phi\bigg),\notag\\
    &dy^-=\Omega^2\bigg(4\sin^2\big(\frac{\phi}{2}\big)\sin^2(\tau^-)d\tau^++4\cos^2\big(\frac{\phi}{2}\big)\sin^2(\tau^+)d\tau^--2\sin(\tau^-)\sin(\tau^--\tau^+)\sin(\tau^+)\sin(\phi)d\phi\bigg),\notag\\
    &dy=\Omega^2\bigg(\sin(2\tau^-)\sin(\phi)d\tau^+-\sin(2\tau^+)\sin(\phi)d\tau^-+\sin(\tau^--\tau^+)(\sin(\tau^--\tau^+)-\cos(\phi)\sin(\tau^-+\tau^+))d\phi\bigg).
\end{align}
\normalsize
We define our light-ray operators at $y^-=0$ which maps to $\tau^-=0$ on the cylinder. The above transformation rules simplify on this null hypersurface resulting in,
\begin{align}
    E^A=M^A_B (E')^B,
\end{align}
where,
\begin{align}
    M^A_B=\frac{1}{(1+\cos(\phi))^2}\begin{pmatrix}
        \cos(\phi)+\csc^2(\tau)&\cos(\phi)\cot^2(\tau)&-\cot(\tau)\csc(\tau)\sin(\phi)\\
        \cot^2(\tau)&1+\cos(\phi)\csc^2(\tau)&-\cot(\tau)\csc(\tau)\sin(\phi)\\
        -\cot(\tau)\sin(\phi)&\cot(\tau)\sin(\phi)&(1+\cos(\phi))\csc(\tau)
    \end{pmatrix}.
\end{align}
The conformal factor simplifies for $\tau^-=0$,
\begin{align}
    \Omega_{\tau^-=0}=\frac{1}{\sin(\tau)(1+\cos(\phi))}.
\end{align}
Taking into account the Weyl rescaling of the metric after this coordinate transformation, we obtain the following local Lorentz transformation matrix,
\begin{align}
    \Lambda^A_B=\Omega^{-1}M^A_B.
\end{align}
This quantity satisfies,
\begin{align}
    \Lambda^T \eta \Lambda=\eta,
\end{align}
where $\eta=\text{diag}(-1,1,1)$ is the Minkowski metric in the local frame. To derive the transformation laws of the local spinors, we demand,
\begin{align}
    S(\Lambda)\gamma^I S^{-1}(\Lambda)=\Lambda^I_J \gamma^J.
\end{align}
Further, we impose that $S(\Lambda)$ is an $SL(2,\mathbb{R})$ (the spin group) matrix,
\begin{align}
    \text{Det}(S(\Lambda))=1.
\end{align}
This fixes the matrix $S$ to be,
\begin{align}
    S(\Lambda)=\begin{pmatrix}
     \sqrt{\sin(\tau^+)}&-\frac{\cos(\tau^+)\tan(\frac{\phi}{2})}{\sqrt{\sin(\tau^+)}}\\
     0&\frac{1}{\sqrt{\sin(\tau^+)}}
    \end{pmatrix}.
\end{align}
A general spinor in flat spacetime $\lambda_a$ is of the form,
\begin{align}
    \lambda_a=\begin{pmatrix}
        \lambda_{\downarrow}\\
        \lambda_{\uparrow}
    \end{pmatrix}.
\end{align}
Under this transformation we find,
\begin{align}
    \begin{pmatrix}
        \lambda_{\downarrow}\\
        \lambda_{\uparrow}
    \end{pmatrix}\to \begin{pmatrix}
        \sqrt{\sin(\tau^+)}\lambda_{\downarrow}-\frac{\cos(\tau^+)\tan(\frac{\phi}{2})}{\sqrt{\sin(\tau^+)}}\lambda_{\uparrow}\\
        \frac{1}{\sqrt{\sin(\tau^+)}}\lambda_{\uparrow}
    \end{pmatrix}.
\end{align}
Thus we find $\lambda^{\text{flat}}_{\uparrow}=\sqrt{\sin(\tau^+)}\lambda_{\uparrow}^{\text{cyl}}$.
Therefore, at $\tau^-=0$ (which corresponds to $y^-=0$), the $\lambda_{\uparrow}$ does not mix with $\lambda_{\downarrow}$. This will be important for the supersymmetric light-ray operator that we discuss below.
\subsection{Transformation of light-ray operators}
Let us begin with the transformation of the ANEC operator $\mathcal{E}(y)$. In flat spacetime we have,
\begin{align}
    \mathcal{E}(y)=\int_{-\infty}^{\infty}dy^+~T_{++}(y^-=0,y^+,y).
\end{align}
At $y^-=0$ which maps to $\tau^-=0$ the coordinate transformations are,
\begin{align}
    y^+=-\frac{\cot(\tau^+)}{\cos^2\big(\frac{\phi}{2}\big)},y=\tan\big(\frac{\phi}{2}\big)\iff \phi=2\arctan(y),\tau^+=\arccot\bigg(\frac{-y^+}{(1+y^2)}\bigg).
\end{align}
For fixed $\phi$ we find,
\begin{align}
    dy^+=\frac{1}{\cos^2\big(\frac{\phi}{2}\big)}\csc^2(\tau^+)d\tau^+.
\end{align}
The limits of the integral map to $0$ to $\pi$. As for the stress tensor we find,
\begin{align}
    T_{++}(y^-=0,y^+,y)&=\Omega^{-1}\frac{\partial x^{\mu'}}{\partial y^+}\frac{\partial x^{\nu'}}{\partial y^+}T_{\mu' \nu'}(\tau^-=0,\tau^+,\phi)\notag\\
    &=\bigg(\frac{\partial\tau^+}{\partial y^+}\bigg)^2\Omega^{-1}T_{++}(\tau^-=0,\tau^+,\phi)=2\sin^5(\tau^+)\cos^6\big(\frac{\phi}{2}\big)T_{++}(\tau^-=0,\tau^+,\phi).
\end{align}
It is important to note that the $+$ indices on the RHS refer to the cylinder $\tau^+$ indices in contrast to the LHS where they correspond to the flat $y^+$ indices. Therefore,
\begin{align}
    \mathcal{E}(y)=2\cos^4\big(\frac{\phi}{2}\big)\int_{0}^{\pi}d\tau^+ \sin^3(\tau^+)T_{++}(\tau^-=0,\tau^+,\phi)=\bigg(\frac{\partial \phi}{\partial y}\bigg)^{2}\mathcal{E}(\phi),
\end{align}
where we identify the cylinder operator,
\begin{align}
    \mathcal{E}(\phi)=\frac{1}{2}\int_{0}^{\pi}d\tau^+ \sin^3(\tau^+)T_{++}(\tau^-=0,\tau^+,\phi).
\end{align}
Next, we derive the transformation of the supersymmetric light-ray operator,
\begin{align}
    q(y)=\int_{-\infty}^{\infty}dy^+~\mathcal{J}_{+\uparrow}(y^-=0,y^+,y).
\end{align}
Under the coordinate transformation and Weyl rescaling we find,
\begin{align}
    \mathcal{J}_{+\uparrow}(y^-=0,y^+,y)&=\Omega^{-\frac{3}{2}}\frac{\partial x^{\mu'}}{\partial y^+}(S(\Lambda)^{-1})_a^b \mathcal{J}_{\mu' b}(\tau^-=0,\tau^+,\phi)\notag\\
    &=2\sqrt{2}\cos^3\big(\frac{\phi}{2}\big)\big(\sin(\tau^+)\big)^{\frac{3}{2}}\cos^2\big(\frac{\phi}{2}\big)\sin^2(\tau^+)\sqrt{\sin(\tau^+)}\mathcal{J}_{+\uparrow}(\tau^-=0,\tau^+,\phi)\notag\\&=2\sqrt{2}\cos^5\big(\frac{\phi}{2}\big)\sin^4(\tau^+)\mathcal{J}_{+\uparrow}(\tau^-=0,\tau^+,\phi).
\end{align}
Therefore,
\begin{align}
    q(y)&=2\sqrt{2}\cos^3\big(\frac{\phi}{2}\big)\int_{0}^{\pi}d\tau^+\sin^2(\tau^+)\mathcal{J}_{+\uparrow}(\tau^-=0,\tau^+,\phi)\notag\\
    &=\bigg(\frac{\partial \phi}{\partial y}\bigg)^{\frac{3}{2}}q(\phi),
\end{align}
where we identified the cylinder light-ray supersymmetry operator,
\begin{align}
    q(\phi)=\int_{0}^{\pi}d\tau^+\sin^2(\tau^+)\mathcal{J}_{+\uparrow}(\tau^-=0,\tau^+,\phi).
\end{align}
As a check,
\begin{align}
    &\{q(\phi_1),q(\phi_2)\}=\bigg(\frac{\partial y_1}{\partial \phi_1}\bigg)^{\frac{3}{2}}\bigg(\frac{\partial y_2}{\partial \phi_2}\bigg)^{\frac{3}{2}}\{q(y_1),q(y_2)\}=\frac{1}{8}\sec^3\big(\frac{\phi_1}{2}\big)\sec^3\big(\frac{\phi_2}{2}\big)2\delta(y_1-y_2)\mathcal{E}(y_2).
\end{align}
We now use the identity,
\begin{align}
    \delta(y_1-y_2)=2\cos^2\big(\frac{\phi_1}{2}\big)\delta(\phi_1-\phi_2).
\end{align}
This yields,
\begin{align}
    \{q(\phi_1),q(\phi_2)\}=\frac{1}{2}\sec^4\big(\frac{\phi_1}{2}\big)\delta(\phi_1-\phi_2)\mathcal{E}(y_2)=2\delta(\phi_1-\phi_2)\mathcal{E}(\phi_2),
\end{align}
which is the correct relation. We define the modes,
\begin{align}
    &M_k=\int_0^{2\pi}d\phi~e^{ik\phi}\mathcal{E}(\phi),\notag\\
    &F_r=\int_0^{2\pi}d\phi~e^{ir\phi}q(\phi),r\in\mathbb{Z}+\frac{1}{2}.
\end{align}
The resulting mode algebra is,
\begin{align}
    \{F_r,F_s\}=2M_{r+s},
\end{align}
which is the defining relation in terms of modes of light-ray supersymmetry. 

Finally, let us consider the transformation of the $R-$symmetry light-ray operator in $\mathcal{N}=2$ theories. We have,
\begin{align}
    J^{(R)}_{+}(y^-=0,y^+,y)&=\Omega^{-1}\frac{\partial x^{\mu'}}{\partial y^+}J_{\mu'}(\tau^-=0,\tau^+,\phi)=\Omega^{-1}\bigg(\frac{\partial\tau^+}{\partial y^+}\bigg)J^{(R)}_{+}(\tau^-=0,\tau^+,\phi)\notag\\&=2\sin^3(\tau^+)\cos^4\big(\frac{\phi}{2}\big)J^{(R)}_{+}(\tau^-=0,\tau^+,\phi).
\end{align}
Therefore,
\begin{align}
    r(y)=2\cos^2\big(\frac{\phi}{2}\big)\int_{0}^{\pi}d\tau^+ \sin(\tau^+)J^{(R)}_{+}(\tau^-=0,\tau^+,\phi)=\frac{\partial\phi}{\partial y}r(\phi).
\end{align}
\section{The Twist Gap and the Spectral Assumption}\label{app:Closure}
In this appendix, we detail our assumptions on the spectrum of the SCFT. We assume that the theory is interacting and contains no low twist primary operators except the identity (which has $\tau=0$) and the members of the stress tensor multiplet all of which have $\tau=1$.
\subsection{Constraining the Algebra}
Let us first see the implications of this for the Strominger-Wei algebra. In \cite{Strominger:2026yrh}, the authors make the closure assumption,
\begin{align}
    [w^p_{\Bar{m},m},w^q_{\Bar{n},n}]=\sum_r c_{r}(p,q;\Bar{m},\Bar{n};m,n)w^{r}_{\Bar{m}+\Bar{n},m+n}.
\end{align}
We now use the fact that the ANEC modes, $w^{p}_{1-p,p-2}$, are lowest weight states of this algebra. Therefore $w^p_{\Bar{m},m}$ can have it's holomorphic weight lowered using $L_{-1;0}$ a maximum of $m-p+2$ times. Similarly, $w^q_{\Bar{n},n}$ can have it's holomorphic weight lowered a maximum of $n-q+2$ times. Therefore, the total holomorphic depth of the left hand side is $m+n-p-q+4$. As for the right hand side, it cannot have a holomorphic depth greater than the left hand side. Therefore, 
\begin{align}
    m+n-r+2\le m+n-p-q+4\implies r\ge p+q-2.
\end{align}
Performing a similar counting for the anti-holomorphic depth we find,
\begin{align}
    \Bar{m}+\Bar{n}-1+r\le \Bar{m}-1+p+\Bar{n}-1+q\implies r\le p+q-1.
\end{align}
Putting these two conditions together we find,
\begin{align}
    &p+q-2\le r\le p+q-1\implies r\in\{p+q-1,p+q-2\},
\end{align}
which are indeed the values that occur in the algebra \eqref{LLambdaw1infinity}. However, this follows from the assumption that the commutator of $w^p_{\Bar{m},m}$ is closed and modes apart from $w^p_{\Bar{m},m}$ do not feature. Since the $w^p_{\Bar{m},m}$ are constructed out of the stress tensor defined on the null sheet ($y^-=0$ or $\tau^-=0$), we assume that there are no low twist primaries that can feature in the commutator of the stress tensors. Schematically,
\begin{align}
    [T,T]\supset1+T+\cdots.
\end{align}
As discussed in \cite{Besken:2020snx}, the existence of $\Delta=1$ scalars or conserved higher spin currents like in the free theory, could potentially modify the algebra. Therefore, under this closure assumption, the Strominger-Wei algebra follows.

Now for our supersymmetric setting, we must make a similar assumption. Consider $\mathcal{N}=1$ theories for concreteness. We make the assumption that,
\begin{align}
    &\{\mathcal{J},\mathcal{J}\}\supset 1+T+\cdots,\notag\\
    &[\mathcal{J},T]\supset \mathcal{J},
\end{align}
where once again, we use the fact that the only additional primary apart from the stress tensor with twist $1$ is the supersymmetry current. Thus, we write down the ansatz for the anti-commutator,
\begin{align}\label{GGansatz1}
    \{G^p_{\Bar{m},m},G^{q}_{\Bar{n},n}\}=\sum_{r}c_r(p,q;\Bar{m},\Bar{n};m,n) w^{r}_{\Bar{m}+\Bar{n},m+n}.
\end{align}
Using the fact that the lowest weight modes are $G^p_{1-p,p-\frac{3}{2}}$ we find using arguments similar to the ones used for the $[w,w]$ commutator that,
\begin{align}
    &m+n-r+2\le m+n-p-q+3\implies r\ge p+q-1,\notag\\
    &\Bar{m}+\Bar{n}+r-1\le \Bar{m}-1+p+\Bar{n}-1+q\implies r\le p+q-1,\notag\\
    &\implies r=p+q-1,
\end{align}
which is just one term and what features in the algebra \eqref{LLambdaw1infinity}.

\subsection{The structure constants from induction}
Having found (under the closure assumption) that the $\{G,G\}$ anti-commutator \eqref{GGansatz1} involves only $r=p+q-1$, we now use the light-ray supersymmetry algebra \eqref{lightraysusyrelationNeq1}, along with the principle of mathematical induction to derive the value of the structure constants. For the lowest weight modes we know from \eqref{lightraysusyrelationNeq1} that,
\begin{align}\label{lightraysusyrelationNeq1app}
    \{G^p_{1-p,p-\frac{3}{2}},G^{q}_{1-q,q-\frac{3}{2}}\}=2i w^{p+q-1}_{2-p-q,p+q-3}.
\end{align}
Given a general $G^p_{\Bar{m},m}$, we know that $L_{-1;0}$ and $\Bar{L}_{-1;0}$ lower respectively the holomorphic and anti-holomorphic weights.
\begin{align}
    &[L_{-1;0},G^p_{\Bar{m},m}]=(p-m-\frac{3}{2})G^p_{\Bar{m},m-1},\notag\\
    &[\Bar{L}_{-1;0},G^p_{\Bar{m},m}]=(1-p-\Bar{m})G^p_{\Bar{m}-1,m}.
\end{align}
We also know that,
\begin{align}
    &[L_{-1;0},w^p_{\Bar{m},m}]=(p-m-2)w^p_{\Bar{m},m-1},\notag\\
    &[\Bar{L}_{-1;0},w^p_{\Bar{m},m}]=(1-p-\Bar{m})w^p_{\Bar{m}-1,m}.
\end{align}
We use the graded Jacobi identity,
\small
\begin{align}\label{Jac1}
    &0=[L_{-1;0},\{G^p_{\Bar{m},m},G^q_{\Bar{n},n}\}]-\{G^p_{\Bar{m},m},[L_{-1;0},G^q_{\Bar{n},n}]\}-\{G^q_{\Bar{n},n},[L_{-1;0},G^p_{\Bar{m},m}]\}\notag\\
    &=(p+q-m-n-3)c(p,q;\Bar{m},\Bar{n};m,n)-(p-m-\frac{3}{2})c(p,q;\Bar{m},\Bar{n};m-1,n)-(q-n-\frac{3}{2})c(p,q;\Bar{m},\Bar{n};m,n-1).
\end{align}
\normalsize
Similarly, 
\small
\begin{align}\label{Jac2}
     &0=[\Bar{L}_{-1;0},\{G^p_{\Bar{m},m},G^q_{\Bar{n},n}\}]-\{G^p_{\Bar{m},m},[\Bar{L}_{-1;0},G^q_{\Bar{n},n}]\}-\{G^q_{\Bar{n},n},[\Bar{L}_{-1;0},G^p_{\Bar{m},m}]\}\notag\\
    &= (2-p-q-\Bar{m}-\Bar{n})c(p,q;\Bar{m},\Bar{n};m,n)-(1-p-\Bar{m})c(p,q;\Bar{m}-1,\Bar{n};m,n)-(1-q-\Bar{n})c(p,q;\Bar{m},\Bar{n}-1;m,n).
\end{align}
\normalsize
To solve \eqref{Jac1} and \eqref{Jac2}, we define,
\begin{align}
    a=\Bar{m}+p-1, b=m-p+\frac{3}{2}, d=\Bar{n}+q-1,e=n-q+\frac{3}{2}.
\end{align}
Suppressing the fixed $p,q$ indices, we denote the structure constants as $c(p,q;\Bar{m},\Bar{n};m,n)=C_{a,b;d,e}$. \eqref{Jac1} and \eqref{Jac2} become,
\begin{align}\label{Jac12}
    &(b+e)C_{a,b;d,e}=b C_{a,b-1;d,e}+e C_{a,b;d,e-1},\notag\\
    &(a+d)C_{a,b;d,e}=a C_{a-1,b;d,e}+d C_{a,b;d-1,e}.
\end{align}
The light-ray supersymmetry algebra \eqref{lightraysusyrelationNeq1app} gives $C_{0,0;0,0}=2i$ for all $p,q$. Let $N=a+b+d+e$ by the variable on which we perform mathematical induction. Assuming that at depth $N-1$, the value of the structure constants are $2i$, we find if $b+e\ne 0$, using the first equation in \eqref{Jac12} that,
\begin{align}
    C_{a,b;d,e}=2i.
\end{align}
If $b+e=0$, then we can use the second equation of \eqref{Jac12} which also gives the value $2i$. Therefore we find,
\begin{align}
    c(p,q;\Bar{m},\Bar{n};m,n)=2i,
\end{align}
which is what appears in the algebra \eqref{LLambdaw1infinityLambda-1}.
\section{The Graviton-Gravitino Algebra from Jacobi Identities}\label{app:Jacobi}
In this appendix, we derive the algebra between the graviton and gravitino modes using the Jacobi identity and the expressions for $[w,w]$ and $\{G,G\}$. We have,
\begin{align}
    [w^r_{\Bar{o},o},\{G^p_{\Bar{m},m},G^q_{\Bar{n},n}\}]-\{[w^r_{\Bar{o},o},G^p_{\Bar{m},m}],G^q_{\Bar{n},n}\}-\{[w^r_{\Bar{o},o},G^q_{\Bar{n},n}],G^p_{\Bar{m},m}\}=0.
\end{align}
We use the expressions for $[w,w]$ and $\{G,G\}$ from \eqref{LLambdaw1infinity}. For the mixed commutator we write down the ansatz,
\begin{align}
    [w^p_{\Bar{m},m},G^q_{\Bar{n},n}]=c_1(p,q;\Bar{m},\Bar{n};m,n)G^{p+q-2}_{\Bar{m}+\Bar{n},m+n}-\Lambda c_2(p,q;\Bar{m},\Bar{n};m,n)G^{p+q-1}_{\Bar{m}+\Bar{n},m+n}.
\end{align}
At $\order{\Lambda^0}$ we find the following constraint:
\begin{align}
    \bigg(\Bar{m}+\Bar{n}+\Bar{o}(p+q-2)-(\Bar{m}+\Bar{n})r-c_1(r,p;\Bar{o},\Bar{m};o,m)-c_1(r,q;\Bar{o},\Bar{n};o,n)\bigg)=0.
\end{align}
At $\order{\Lambda}$, we require,
\begin{align}
    \bigg(-o(p+q-3)+(m+n)(r-2)+c_2(r,p;\Bar{o},\Bar{m};o,m)+c_2(r,q;\Bar{o},\Bar{n};o,n)\bigg)=0.
\end{align}
Setting $q=p,\Bar{n}=\Bar{m},n=m$, gives us the solutions,
\begin{align}
    &c_1(p,q;\Bar{m},\Bar{n};m,n)=\Bar{m}(q-1)-\Bar{n}(p-1),\notag\\
    &c_2(p,q;\Bar{m},\Bar{n},m,n)=m(q-\frac{3}{2})-n(p-2),
\end{align}
which are indeed what appear in the algebra \eqref{LLambdaw1infinity}. It is also easy to check that the remaining Jacobi identities are identically satisfied.
\bibliographystyle{JHEP}
\bibliography{biblio}

\end{document}